\documentclass[aps,prl,preprint, superscriptaddress,showkeys]{revtex4-2}
\usepackage{wrapfig}

\usepackage{graphicx}
\usepackage{dcolumn}
\usepackage{bm}
\usepackage{float}

\usepackage{mathtools}
\usepackage{capt-of}
 \usepackage{stfloats}
 \usepackage{caption}

\begin{document}


\title{Collective motion of active algal rotors yield \\spin and drift particles}

\author{Shefali Srivastava}
\author{Snigdha Mohanty}
\author{Prince Vibek Baruah}
\affiliation{Department of Physics, Indian Institute of Science, Bangalore, India 560012}%

\author{Aparna Baskaran}
\affiliation{Martin Fisher School of Physics, Brandeis University, Waltham, Massachusetts 02453, USA}%

\author{Shibananda Das}
\affiliation{Department of Physics, Indian Institute of Science, Bangalore, India 560012} %
 
\author{Prerna Sharma}%
 \email{prerna@iisc.ac.in}
\affiliation{Department of Physics, Indian Institute of Science, Bangalore, India 560012}%

\date{\today}

\begin{abstract}
Uniflagellate \textit{Chlamydomonas reinhardtii} cells are active rotors that continuously spin due to self-generated torques.  When a few such cells come into close proximity, hydrodynamic interactions spontaneously produce bound states consisting of individually spinning rotors that move along circular trajectories over long time scales. Beyond pairs and small clusters, we observe stable hexagonal clusters that rotate collectively and retain their structure in the dilute regime. Dense suspensions show further complexity wherein the hexagonal clusters continuously assemble and disassemble along with continuous exchange of constituent cells. These highly dynamic suspensions surprisingly also host long lived linear trajectories of active rotors whose occurrence is maximal at a well-defined area fraction. Our results demonstrate how hydrodynamic coupling among active biological rotors generates emergent motile structures with properties absent at the single-cell level, providing a route from localized rotational activity to large-scale collective transport in active matter.

\end{abstract}

\maketitle
\section{\label{sec:level1}Introduction}

Active matter consists of self-driven units that continuously convert energy into mechanical motion \cite{Soft_active, Active_colloids, Hydro_swimming}. Interactions among such non-equilibrium units produces dynamic collective states such as flocks, swarms, clusters and spontaneous flows \cite{Soft_active} that simply have no equilibrium counterpart. These states can be observed across a wide range of scales, from bacterial colonies and synthetic colloids to macroscopic animal flocks \cite{Soft_active, Active_colloids}. Much of this phenomenology was first established for linear self-propelled particles \cite{self_motile, Squirmer_rods}, which break time-reversal symmetry by moving along their own axis. More recently, the broader class of chiral active matter has gained attention: it breaks parity with constituents that rotate, or move along curved paths, with a well-defined handedness \cite{Chiral_Active_Matter, CS_to_turbulence}. At the single-particle level, chirality is best known through circle swimmers \cite{CS_motors, CS_to_turbulence}. Any asymmetry in body shape or propulsion couples translation to rotation, so a swimmer traces circles in two dimensions and helices in three dimensions \cite{Brownian_circle_swimmer, Asymmetric_self_propelling}. Examples range from E. coli \cite{E_coli_swimright} and sperm cells near walls \cite{array_sperm_cells} to L-shaped self-phoretic colloids \cite{Asymmetric_self_propelling} and field-actuated Janus particles \cite{Temp_concept_active_colloid, Rotating_crystals_janus}.

Hydrodynamic models capture both isolated circle swimmers and their interactions \cite{Model_CircleSwimmer, Swimming_in_circles, Hydro_swimming}, including bound orbiting states of chiral squirmers\cite{Chiral_squirmers} and circling particles that draft one another \cite{Drafting}. The limiting case of circle swimmers is an active rotor, which spins in place rather than translates \cite{Self_propulsion_rotors_Fily}. Here it matters whether the rotation is driven by an external torque or generated by the particle itself \cite{Self_propulsion_rotors_Fily, Memb_rot_motors}. Externally driven rotors transfer torque to the fluid and interact through a long-ranged $1/r^2$ azimuthal flow \cite{Self_propulsion_rotors_Fily, Plane-confined_rotors}. Self-actuated rotors exert no net torque, so this term vanishes and only weaker, shorter-ranged interactions remain. Even so, pairs and small groups of torque-free rotors can translate along linear or circular paths through their mutual hydrodynamic interactions \cite{Self_propulsion_rotors_Fily, Chiral_rotors_chemotaxis, Active_rotors_2011}. 

The collective behavior of chiral active matter has mostly been studied at the level of the whole ensemble, and a recurring finding is that chirality fundamentally reshapes transport and ordering in the system \cite{Chiral_Active_Matter}. Early experiments on magnetically driven rotating disks demonstrated that local rotation alone can generate large-scale self-organization \cite{Magnetized_disks, Aggregation_chiral_spinners}. Subsequent theory established chirality as a key control parameter, predicting rotating flocks with enhanced polar order \cite{Flocking, Micro_flock_micro_clusters}, chiral active turbulence \cite{CS_to_turbulence, Active_turbulence_spinners}, and transport governed by non-dissipative odd viscosity \cite{Hall_like_active_chiral, odd_viscosity_elasticity, Odd_viscosity, low_Re_oddhall_viscosity}.  Particle-based models with odd interactions have predicted bubble phases \cite{Bubble, Bubble_review} and rotating hexatic patches \cite{Chiral_LJ_fluid}, and simulations of hydrodynamically coupled spinners have predicted vortex clusters \cite{clustering_PS_spinners, Binary_microrotors, rotating_disks_finiteRe} and hyperuniform states \cite{Hyperuniform_vortex_rotor, hyperuniform_2019}. Magnetic colloids have since tested these ideas, with spinners and rollers showing odd free-surface flows \cite{Odd_free_flows}, arrested phase separation \cite{Arrested_phase}, dynamic lattices \cite{Active_spinner_materials}, whorl-forming odd crystals \cite{Whorls}, coexisting active turbulence and odd viscosity \cite{Colloidal_rods}, and vortices that spontaneously switch handedness \cite{Magnetic_rollers}. Chiral activity also drives network percolation \cite{Percolation} and synchronized circular motion in light-driven swimmers \cite{Marangoni}.

Living chiral systems tell a similar story. Spinning Volvox colonies near a wall form hydrodynamically bound pairs that “waltz” and “minuet” around each other \cite{Dancing_Volvox}. Fast-swimming \textit{Thiovulum majus} bacteria assemble into two-dimensional crystals of rotating cells \cite{Bacteria_2D_crystals}, and thousands of developing starfish embryos form living chiral crystals with odd elastic dynamics \cite{Living_Chiral_Crystals}. Circle-swimming algae settle into a disordered hyperuniform state \cite{hyperuniform}. Across these synthetic and living systems, the central questions have concerned large-scale behavior: structure and order, emergent flow fields, and transport coefficients such as odd viscosity \cite{odd_viscosity_elasticity} and odd diffusivity \cite{Odd_diffusivity}. Moreover, most experimental rotors are spun by an external field \cite{torque_driven_colloids_interfaces}, and the self-actuated biological rotors studied so far crystallize rather than flow \cite{Bacteria_2D_crystals, Living_Chiral_Crystals}.

A suspension of self-spinning cells that remains fluid was recently reported by Eisenmann et al. \cite{arxiv_2026}, using a uniflagellar mutant of the microalga \textit{Chlamydomonas reinhardtii}. With a single flagellum, these cells cannot swim; instead, they spin in place near a wall with a shared handedness. Because each cell is torque-free, its rotation is balanced by a counter-rotating spiral flow that both draws neighbors in and advects them opposite to the cell’s own spin. Pairs and small clusters therefore orbit in the direction opposite to that of the individual cells, an inversion of chirality between the microscopic and collective scales. Clusters of up to four cells rotate rigidly, while larger clusters melt, and dense suspensions form a percolating chiral fluid with a threshold near an area fraction of 8$\%$, consistent with two-dimensional percolation. The authors further showed that the even diffusivity grows with packing fraction, whereas the odd diffusivity peaks near the percolation threshold. They interpreted the crossover in the ensemble mean-squared displacement, from superdiffusive to diffusive, as cells orbiting within clusters before hopping between them.

These measurements, like most in chiral active matter, are averages over the whole ensemble. They leave open what an individual rotor actually does: how it is captured by a cluster, how long it stays, how it escapes, and how far it travels before it is captured again. Answering these questions requires following single-particle trajectories that switch between distinct modes of motion, which ensemble-averaged displacements and transport coefficients blend together. Here, we study the collective motion of self-spinning uniflagellar C. reinhardtii cells at the level of individual trajectories. Using optical trapping, we assemble pairs and triplets of cells and show that they form bound states that orbit opposite to the cells’ own spin, at a fixed separation of about 20 $\mu m$ set by the cells’ own morphology. Simulations of a minimal bead–flagellum rotor model extend these bound states to larger clusters. Both experiments and simulations reveal transient hexagonal clusters of seven cells as the recurring structural motif. In dense suspensions, single cells alternate between orbiting inside clusters and traveling along nearly straight paths between them; we call these spin-and-drift particles. To quantify this switching, we develop a polymer-statistics toolkit that treats fixed-duration sub-trajectories as conformations of a two-dimensional polymer, characterized by their radius of gyration, end-to-end distance and anisotropy. This analysis shows how trapping and escape depend on packing fraction. It also identifies an intermediate area fraction, about $7–8\%$, at which long, nearly linear trajectories are most frequent.

\section{\label{sec:level1}Results}
\subsection*{Isolated UNI cells are self-spinning rotors}

\textit{Chlamydomonas reinhardtii} (CR) are unicellular microswimmers, ellipsoidal in shape with a long axis $\sim 8 \mu m$ and a short axis $\sim 6 \mu m$ long. Wild-type CRs have two identical flagella at the end of their long axis with a length $\sim 10 \mu m$. The uniflagellate strain of \textit{Chlamydomonas reinhardtii} (``UNI rotor") is genetically modified to produce only one of its 
\begin{figure}[H]
\centering
    \includegraphics[width=\textwidth]{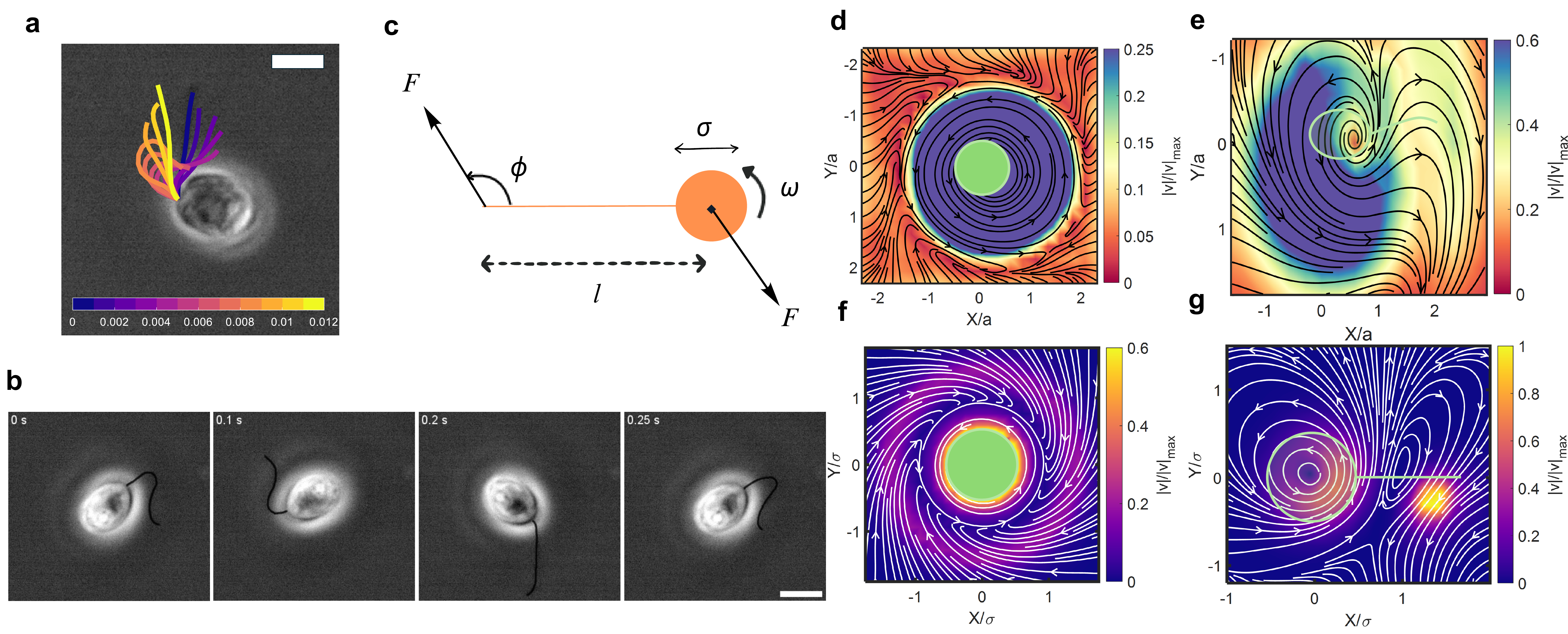} 
   
    \caption{\textit{(a) Phase contrast image of a UNI rotor with its flagellar waveform overlaid. Colorbar shows time stamp in seconds. (b) Phase contrast time-lapse of a single body rotation of an isolated rotor. Contrast of flagella is enhanced by manual tracking. (c) Simulation model: a spherical bead (diameter $\sigma$) with a flagellum of length $l$, rotating at angular frequency $\omega$, exerts an active force $F$ on the fluid at the flagellar tip, at angle $\phi$ to the swimmer's axis. (d) Experimental flow field averaged over all cell orientations and several body-rotation cycles. The light green mask marks the area covered by the cell body. A strong counterclockwise circulation near the body (purple) dominates, with a weaker clockwise vortex (dark red) from the beating flagellum. (e) Experimental flow field in the co-rotating body frame (cell fixed along +x), averaged over beat cycles: body rotation drives counterclockwise flow (purple), while flagellar thrust produces a localized clockwise vortex (faint yellow-green, near the flagellum). (f, g) Simulated flow fields corresponding to (d) and (e). The counterclockwise body-driven and clockwise flagellum-driven flows agree reasonably well between experiment and simulation. Scale bar: 5 $\mu m$.}}
   \label{FLOWFIELD_ONE}
\end{figure}
 \noindent two flagella, the trans-flagellum. The trans-flagellum exerts thrust on the nearby fluid due to its clockwise beating pattern similar to a breaststroke (Fig. \ref{FLOWFIELD_ONE}a), resulting in anticlockwise spinning of the cell. The presence of only a single flagellum causes an asymmetry in the propulsion mechanism. This causes its ellipsoidal body to rotate about an axis perpendicular to the plane of motion, rather than the straight path traversed by its wild type counterpart. Figure \ref{FLOWFIELD_ONE}b displays time-lapse images of a complete body rotation of a UNI rotor. A single, isolated rotor spins at a frequency of roughly $\sim 4-8$ Hz, depending on cell size, while its flagellum beats at approximately $80$ Hz.

To capture the essential hydrodynamic features of a UNI rotor, we model the cell body as a spherical bead of diameter $\sigma$ and represent the flagellar activity by a force $F$ acting on the fluid at a distance $l$ from the bead center (Fig. \ref{FLOWFIELD_ONE}c). An equal and opposite force acts on the bead, together with a compensating torque, ensuring that the active forcing introduces neither net force nor net torque into the swimmer-fluid system. This minimal representation retains the spatial separation between the hydrodynamic contributions of body rotation and flagellar activity without explicitly resolving the flagellar beating dynamics.

\subsection*{The single-rotor flow field is a dipolar, counter-rotating vortex pair}

We map the flow field around an isolated UNI rotor by tracing $200$ nm particles at $100$ frames per second. In the lab frame, the time-averaged fluid flow is dominated by a strong counterclockwise circulation close to the cell body, with a weaker, clockwise vortex further out, generated by the beating flagellum (Fig. \ref{FLOWFIELD_ONE}d). The active rotor simulations accurately capture both the near-field counterclockwise and the far-field clockwise circulation (Fig. \ref{FLOWFIELD_ONE}f). This lab-frame average, however, mixes the contributions of body rotation and flagellar beating. 
We therefore transform the velocity field into the co-rotating body frame, fixing the cell’s long axis along +x and thus the flagellar base toward +x \cite{Debs}. In this frame, the thrust due to the flagellum on the fluid produces a strong, localized clockwise vortex on one side of the body, and the rotation of the cell body produces the counterclockwise fluid flow on the opposite side (Fig. \ref{FLOWFIELD_ONE}e). The single-rotor flow field is therefore a dipolar, counter-rotating vortex pair. 
The minimal rotor model reproduces both counter-rotating contributions to the flow field in co-rotating body frame (Fig. \ref{FLOWFIELD_ONE}g), indicating that their emergence can be captured through the spatial separation of the active force and its compensating torque, without explicitly resolving the flagellar waveform.

 \subsection*{Hydrodynamic interactions yield emergent translation through co-rotating bound states}

\begin{figure}[H]
         \centering
       \includegraphics[width=\textwidth]{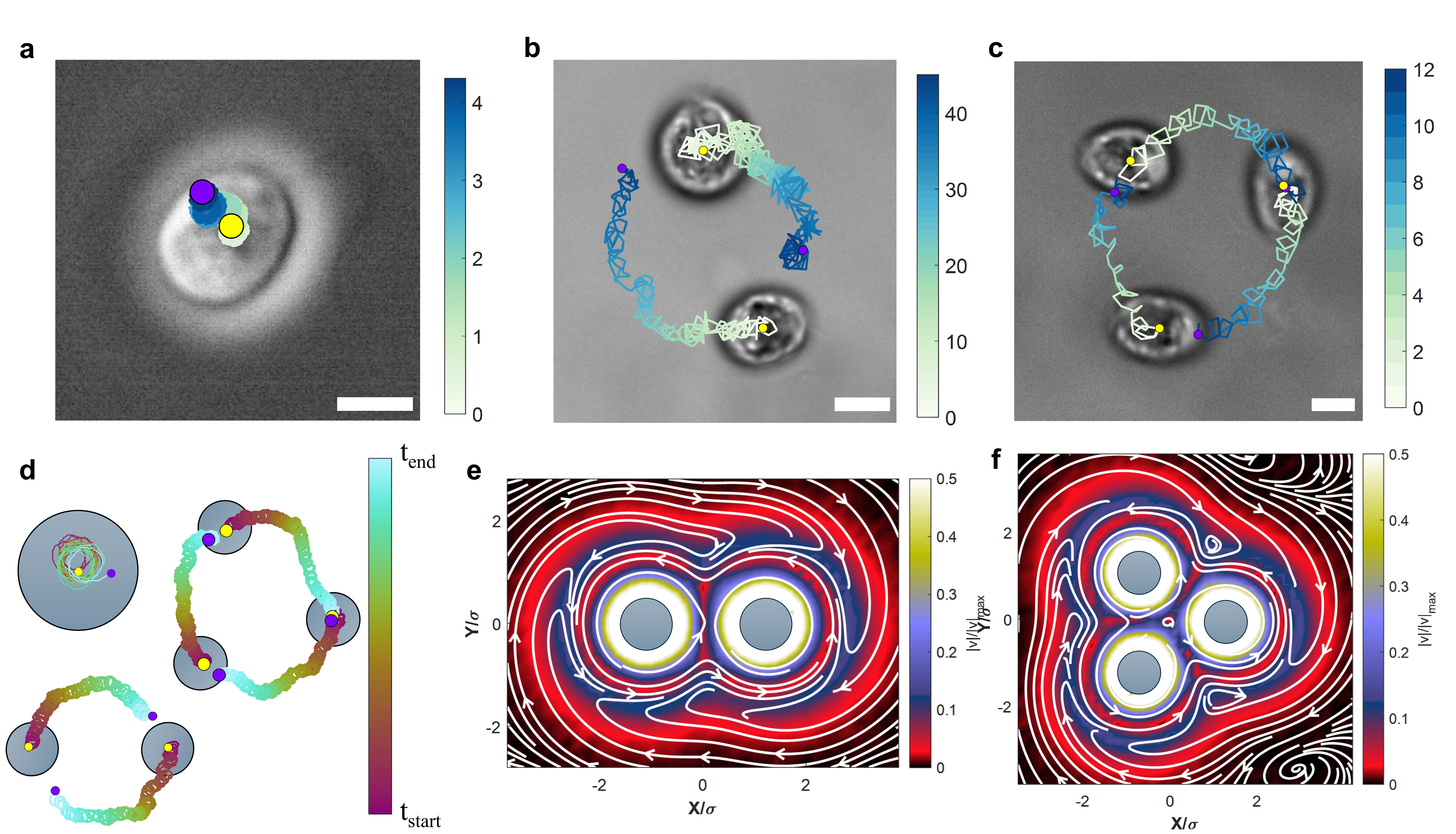}
         \caption{\textit{Phase contrast images of (a) an isolated UNI rotor and its (b) doublet and (c) triplet bound states, overlaid with centroid trajectories (colorbar: elapsed time in s; yellow and purple circles: track start and end). Each rotor spins counterclockwise about its axis, but in a doublet or triplet the rotors orbit clockwise at a fixed separation. Scale bar: 5 $\mu m$ (d) Simulated tracks of single, doublet and triplet rotors (gray circles: bead-swimmer rotors). (e, f) Fluid velocity fields around the doublet (e) and triplet (f): body rotation creates a dumbbell-shaped counterclockwise flow, while the far-field clockwise flow sets an incoming rotor into the same clockwise circular orbit.}}
        
         \label{BOUND_STATES}
     \end{figure}

A rotor in the absence of any neighbor simply rotates at a fixed point on its own axis, without translation. In an ideal noise-free system, its trajectory would look like a fixed point in space. Brownian motion of the rotor acts as noise, causing slight drift and results in a path which is shown in Fig. \ref{BOUND_STATES}a. The distance covered by the cell in around 4 seconds, or $\sim 20$ body rotations, is only around half of its own body size.

 Now, when these rotors spin, they generate flow in the fluid (Fig. \ref{FLOWFIELD_ONE}d,e). This flow in turn should affect the dynamics of other nearby rotors. To test this interaction, we position two UNI rotors nearby each other, using optical trap. We observe two regimes: (1) Beyond a distance of $\sim20 \mu m$, they are unperturbed by each other's presence and behave just like two isolated rotors, spinning at their own spots; (2) As soon as they reach a centroid separation of $\sim20 \mu m$, they start to orbit their common center of mass in the clockwise direction — opposite to the counterclockwise spin of each rotor — while maintaining a fixed distance (Fig. \ref{BOUND_STATES}b). The time period of this two-particle co-rotating bound state is measured to be $\sim60-80$ seconds. That is, this orbital revolution is 300-400 times slower than the intrinsic body rotation. Fily et al. \cite{Self_propulsion_rotors_Fily} has shown that for two active rotors, the pair angular frequency $\Omega  \propto \frac{\omega_o}{r_o^5}$ at separation $r_o$, where $\omega_o$ is the angular frequency of the spinning of an individual rotor about its axis. This holds up well for our system for both experiments and simulations.  
 
  The orbit is stable: the two rotors maintain a nearly fixed separation of $\sim20 \mu m$, close to the combined length of their two flagella. The same separation appears in three-rotor states, which adopt one of two configurations: a doublet with a third rotor circling the pair, or all three rotors tracing a single closed orbit (Fig. \ref{BOUND_STATES}c). The time period of rotation in a 3-rotor configuration is $\sim 30s$, around half of the 2-rotor configuration. UNI rotor bound states lock onto a single, intrinsic length scale, set by the swimmer’s own morphology rather than by the flow alone. Clearly, the range of fluid-mediated interactions is also set by this length scale.
Tracks of single rotor and doublet and triplet rotor bound states obtained from the simulation model are shown in Fig. \ref{BOUND_STATES}d. The gray circles are drawn in the appropriate scale to represent the bead-swimmer rotor particle. Velocity field of the fluid present around the doublet and triplet bound states from simulations are shown in Fig. \ref{BOUND_STATES}e and Fig. \ref{BOUND_STATES}f respectively.  It is apparent that the far-field clockwise flow due to the flagellar beating in the case of a single rotor (Fig. \ref{FLOWFIELD_ONE}d,f) makes a second incoming rotor start translating clockwise in a circular orbit (Fig. \ref{BOUND_STATES}b,d). The doublet emulates the characteristic counter-rotating flow structure of an isolated rotor, with localized counterclockwise circulation around the individual rotor bodies and a collective clockwise circulation surrounding the assembly (dumbbell-shaped red region in Fig. \ref{BOUND_STATES}e). This collective clockwise flow can, in turn, entrain a third rotor, facilitating the formation of larger co-rotating assemblies (Fig. \ref{BOUND_STATES}f).

 \subsection*{Stability of N-particle co-rotating clusters}

The bound states of UNI cells shown in Fig. \ref{BOUND_STATES}b and \ref{BOUND_STATES}c are assembled by starting with a dilute sample of cells and bringing them closer one by one using a single optical trap. It is experimentally challenging to conduct the same process beyond three cells. The simulation model is thus helpful to go beyond three rotors and predict the relative stability of a dynamic 

\begin{figure}[H]
\centering
         \includegraphics[width=\textwidth]{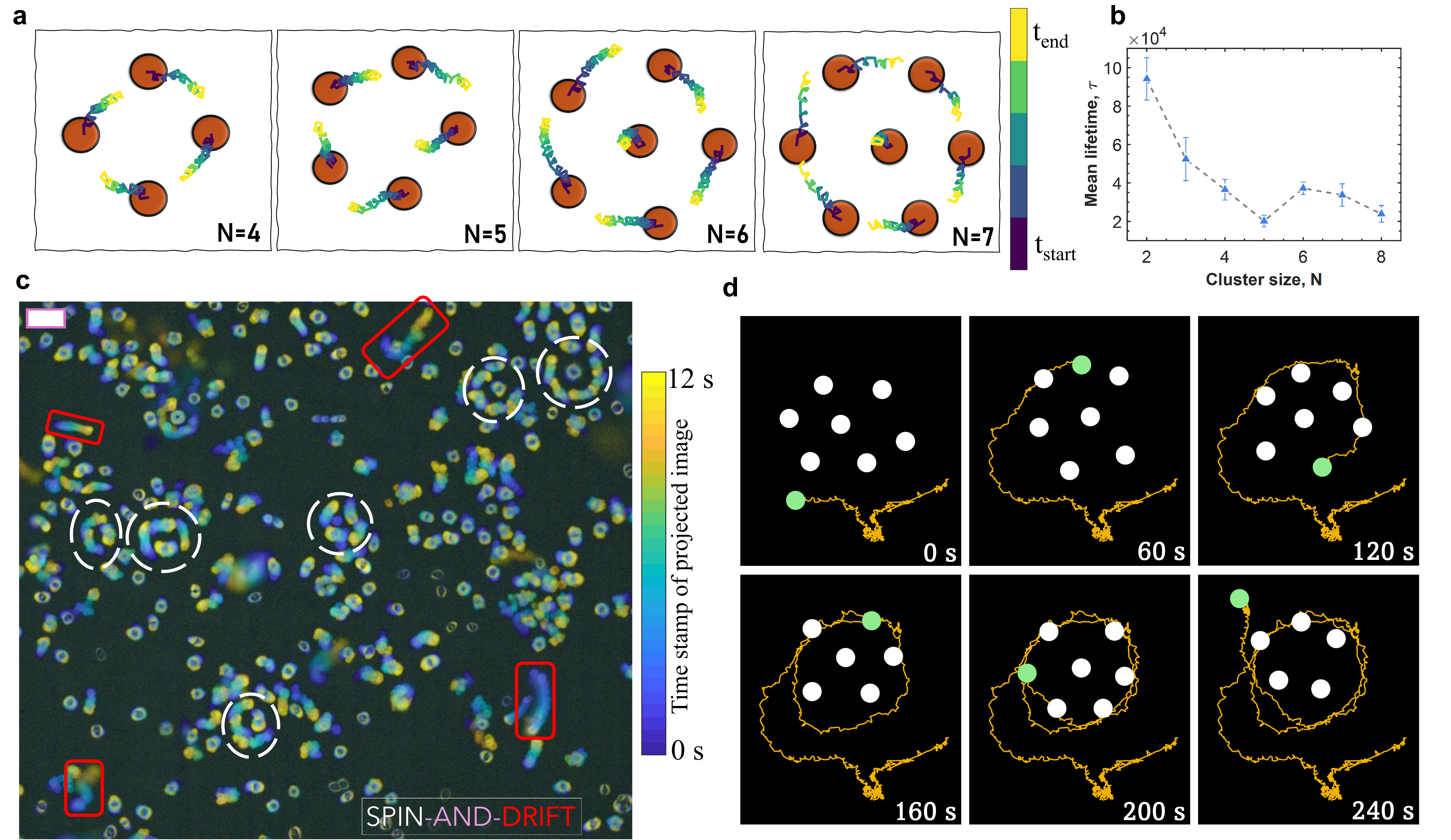}
         \caption{\textit{(a) Patterns formed by isolated N-member clusters of co-rotating bead-swimmer particles. Orange circles mark particles at $t=t_{start}$; overlaid trajectories (colormap purple to yellow for time) show each particle moving in a clockwise circular orbit. (b) Cluster lifetime versus N. (c) Standard-deviation projection of 30 time-color-coded images of the experimental rotor system, showing two modes of single-particle motion: localized orbital confinement (``spin") and linear ballistic tracks (``drift"). Roughly circular spin clusters of N=2 to 8 (white dashed circles) appear throughout the system, continually forming and dismantling as members exchange via jet-like drift streaks (red rectangles). Scale bar: 25 $\mu m$ (d) Time-lapse of a typical spin-and-drift trajectory (orange) over 4 min; the observed rotor is light green and nearby clockwise cluster members are white circles. The rotor moves linearly at t=0 s, curves under its neighbors' flow by t=60 s, joins them at t=120 s, completes two circular orbits by t=200 s, and exits linearly at t=240 s.}}
         \label{N_Particle}
     \end{figure}

\noindent self-assembly of clockwise spinning clusters of $N$ particles. As shown in Fig.~\ref{N_Particle}a, through the overlaid trajectories, the rotors undergo clockwise orbital motion opposite to their intrinsic spin. The considered configurations involve ring-like arrangements for $N=4$ and $5$ to structures with a central rotor surrounded by orbiting neighbours for $N=6$ and $7$.
 
We quantify the structural persistence of each cluster by measuring the time over which each assembly retains its characteristic configuration, accounting for geometry-dependent fluctuations in interparticle separations. The mean lifetime decreases up to $N=5$, rises sharply at $N=6$, and declines thereafter (Fig.~\ref{N_Particle}b). This nonmonotonic trend, particularly the recovery in lifetime upon the emergence of a central rotor in the geometry, highlights that structural persistence depends not only on the number of interacting rotors but also on their spatial organization. Notably, the seven-rotor hexagonal arrangement, observed in collective suspensions, is not the longest-lived isolated assembly. The finite persistence of these assemblies provides a natural connection to the continual cluster rearrangement and rotor exchange underlying the spin-and-drift dynamics observed in the collective system (Fig.~\ref{N_Particle}c,d).

\subsection*{Many-rotor interactions give rise to spin and drift particles}

We investigate the collective motion of a monolayer of UNI rotors as a function of area fraction. The range of area fractions explored experimentally range from $4 \%-14\%$. All the stable configurations corresponding to Fig. \ref{N_Particle}a are indeed found in the collective system of UNI rotors. Tracking individual rotors over extended experimental window of a few minutes reveals striking bimodal trajectory behavior. Single-cell trajectories alternate between two sharply defined dynamical modes. Firstly, when interacting within a local assembly of circulating neighbors, or ``clusters'', a rotor remains spatially localized for multiple revolutions, tracing tightly wound, circular orbits dictated by hydrodynamic co-rotation. Secondly, fluctuations at the periphery of a cluster intermittently break this bound state, ejecting the rotor tangentially along convective streamlines. Once liberated from this, the cell travels along a fast, nearly straight path across several body lengths until it enters the hydrodynamic basin of another local cluster. Single-particle trajectories are characterized by a continuous switch between these two modes: localized orbital confinement and linear ballistic tracks (Fig. \ref{N_Particle}). Hence, we term these entities ``spin-and-drift" particles. 

Spin-and-drift behavior of the rotors arises from the exchange of rotors between localized N-particle clockwise spinning clusters. Figure \ref{N_Particle}c shows these spins and drifts visualized by projecting 30 images across 12 seconds, on top of each other, while color-coding every image according to time. Approximately circular merry-go-round ``spin'' particles (enclosed in white dashed circles) in bundles of N=2 to N=8 can be observed across the entire system.

 They keep forming and dismantling with exchange of members among themselves; the exchange resembling jet-like streaks (enclosed in red rectangles) or ``drift''.  
Looking closely

\begin{figure}[H]
\centering
         \includegraphics[width=\textwidth]{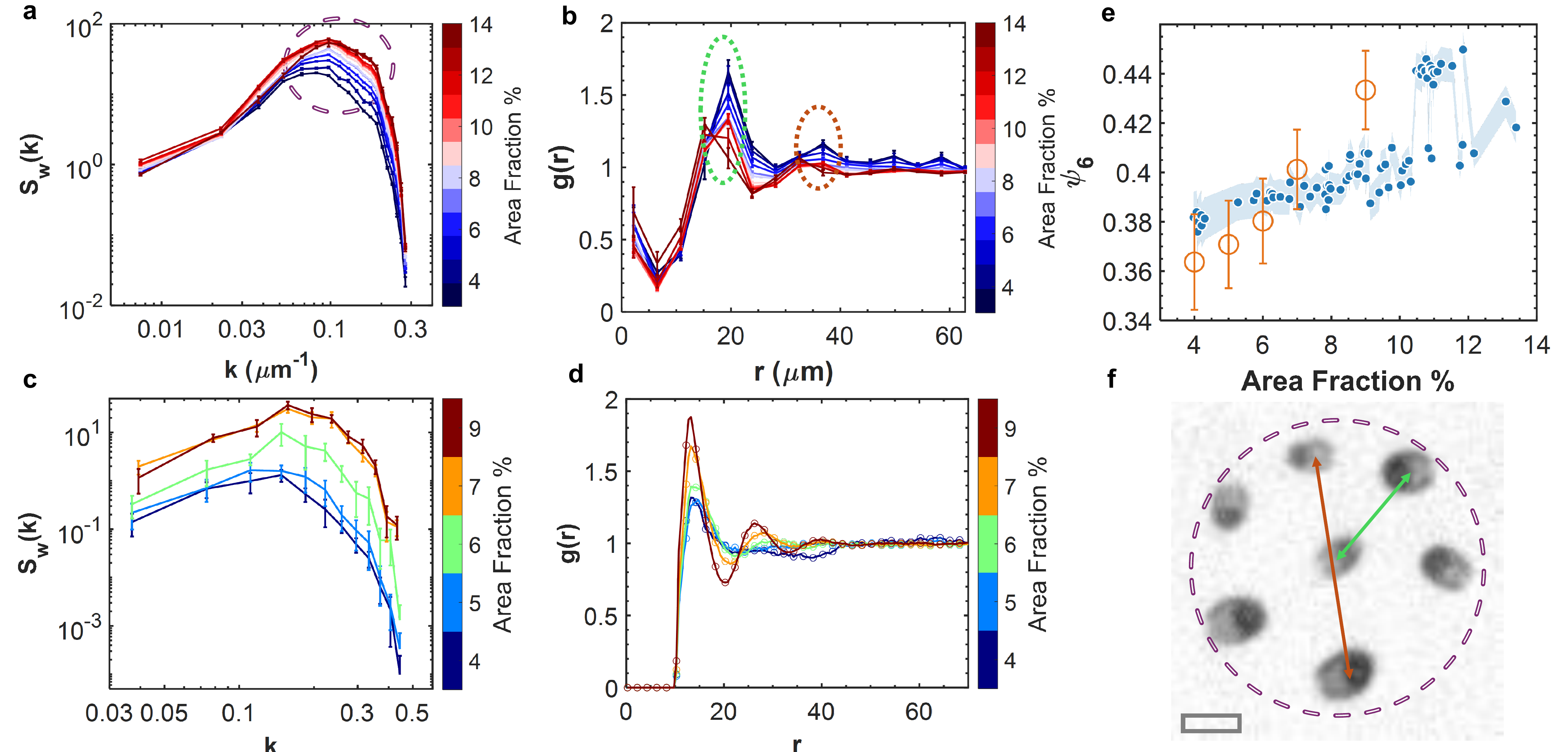}
         \caption{\textit{(a) Structure factor of the coarse-grained vorticity field, giving a characteristic vortex size matching the cluster size ($\sim40–60 \mu m$). (b) Radial distribution function $g(r)$ versus interparticle distance $r$ ($\mu m$). Peaks in green and brown dashed ellipses mark the two characteristic lengths of a hexagonal pattern, shown by same-colored arrows in (f). (c, d) Simulation counterparts of (a) and (b): the broad peak in (c) indicates the cluster-size range, and the peaks at 15 and 25 units in (d) are the two hexagonal inter-particle distances. Error bars: standard error. (e) Hexatic bond-orientational order parameter $\psi_6$ versus area fraction (experiment: blue circles, mean, with shaded standard deviation; simulation: orange circles with error bars). As area fraction rises, the mean inter-particle distance approaches the intrinsic separation ($\sim20 \mu m$), producing more hexagonal clusters. (f) A representative hexagonal cluster in collective UNI rotor motion (purple dashed circle, diameter $\sim50 \mu m$); the same circle drawn in (a) shows this length scale is reflected in the vorticity field. Scale bar: 10 $\mu m$}}
         \label{Hexagon}
     \end{figure}
     \noindent at one such case of a traveling rotor in Fig. \ref{N_Particle}d, it is remarkable how a ballistically moving rotor (colored green) in the vicinity of a clockwise rotating cluster (white particles) changes   its type of motion from linear to a circular orbital one, completes two orbits in $\sim 150$ seconds and again exits the orbit in a linear fashion.
\subsection*{Establishing the emergence of dynamic hexagonal clusters within collective movement}

We have observed qualitatively that the elementary structural motif prominently present in collective rotor system consists of seven rotors: a central cell surrounded by a coordinated ring of six nearest neighbors. Remarkably, the inter-particle separation within these clusters remains locked at $d\approx20 \mu m$, reflecting the stable hydrodynamic bound state identified for isolated pairs. The entire hexagonal cluster undergoes a coherent, collective clockwise rotation, behaving as an active hydrodynamic vortex driven by the cooperative azimuthal flow of its constituents.

We quantify this structural arrangement by exploring the underlying length-scales in the system based on velocity field as well as particle location. For the former, we perform particle tracking velocimetry on the rotor ensemble to obtain the raw velocity field. This is further used to compute the coarse-grained vorticity field and a structure factor based on vorticity, $S_w(k)$. This calculation enables us to take into account the fact that the major length-scale in the system is not driven by just local density. Several circular hydrodynamic flows generated in the collective system gives rise to highly localized regions of clockwise vortices. The broad peak in $S_w(k)$ corresponds to a vortex size of $\sim 40-60 \mu m$ (Fig. ~\ref{Hexagon}a). This vortex size is established firmly when we closely observe the system and find that this vortex size matches exactly with the diameter of the transient hexagonal clusters, shown by the purple dashed line in (Fig. ~\ref{Hexagon}f). Figure~\ref{Hexagon}c shows that similar results are found when same calculations are performed on the centroids of the particles obtained from simulations.

We compute radial distribution function g(r) using centroids of rotors. Across all area fractions, two prominent peaks in g(r) are observed which directly correspond to the hallmark hexagonal pattern shown in Fig. \ref{Hexagon}f: (i) Distance between two rotors; (ii) Distance between two rotors with a third one in between (correspondence shown using green and brown dashed circle around the peaks in Fig. \ref{Hexagon}b and arrows of the same colors in Fig. \ref{Hexagon}f). The simulated suspension exhibits similar spatial correlations (Fig.~\ref{Hexagon}d), with the ratio of the second to the first peak positions being approximately 1.75, close to the characteristic ratio $\sqrt{3}$ expected for local hexagonal packing.

 When area fraction of cells increases, the average distance between two rotors starts becoming closer to the intrinsic inter-particle separation of the system ($\sim 20 \mu m)$, and hence the exchange of members from one vortex to another happens at a very fast rate. Hence, we get very transient hexagonal clusters whose numbers keep on increasing with the packing density. We quantify this by calculating the local hexatic bond-orientational order parameter $\psi_6$, shown in Fig. \ref{Hexagon}e. The estimated $\psi_6$ from the simulation model matches reasonably well with the experimental results. The quantity $\psi_6$ does remain on the lower half of its range ($\sim0.35-0.45$) across all area fractions. This is because of the localized as well as transient nature of the formation of these hexagonal clusters. At a certain point of time, less than 50\% of the monolayer of cells are covered by these clusters. In other regions, there are clusters breaking apart, cells acquiring a linear boost, and nascent vortices of 2 or 3 particles starting to co-rotate.

 \subsection*{Sub-trajectory polymer statistics quantify trapping and escape}

\begin{figure}[H]
\centering
         \includegraphics[width=1\textwidth]{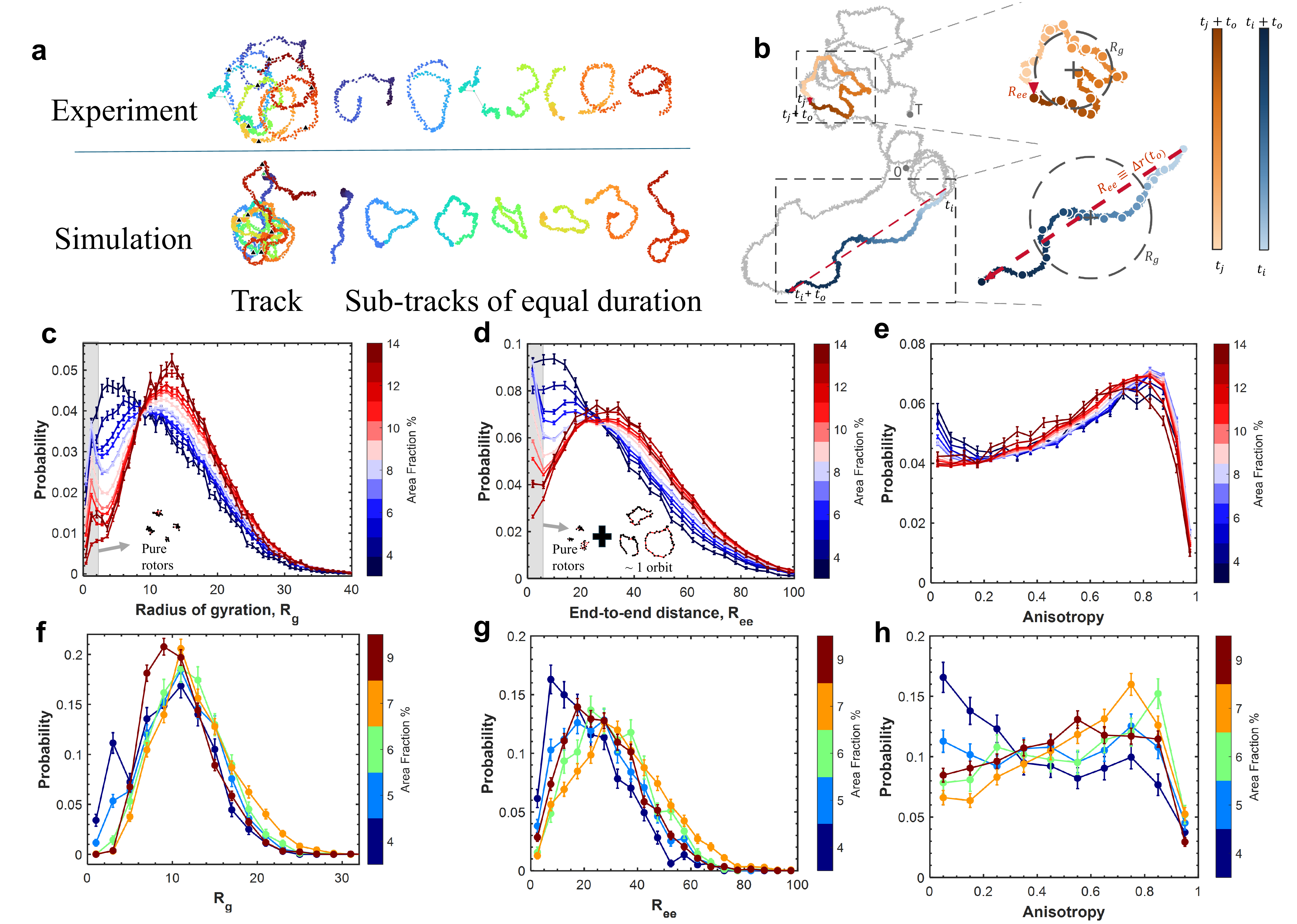}
         \caption{\textit{(a) Representative experimental and simulated trajectories split into equal-duration sub-tracks, ranging from highly circular to slightly curved to very linear (colormap: blue to red for time). (b) Mapping of fixed-duration ($t_o$) sub-tracks as 2D polymers, illustrated with a single bead-swimmer trajectory. (c–e) Probability distributions of radius of gyration $R_g$ (c), end-to-end distance $R_{ee}$ (d) and anisotropy (e) for experimental sub-tracks, pooled and averaged with a sliding window over $3–14\%$ area fraction (each window $\pm 2 \%$). Error bars: standard error. With increasing packing fraction, low-value $R_g$ and $R_{ee}$ peaks (rotors trapped in tight vortex cores) give way to broad, right-shifted distributions (increasingly stretched trajectories). The near-zero peak (gray band) captures pure isolated rotors in $R_g$, and (i) pure rotors and (ii) co-rotating rotors nearing one full orbit in $R_{ee}$. At low area fraction, stable co-rotating clusters coexist with linearly moving particles. From $3 \%$ to $8 \%$, the near-zero anisotropy peak fades as tracks become mostly linear. At $14 \%$, this peak (circular clusters) shrinks, and the high-anisotropy peak shifts left, indicating reduced linearity: dense packing forms many rapidly rearranging, transient clusters, so a particle travels only briefly before being recaptured. (f–h) The same statistics for simulated tracks, whose trends with area fraction match (c–e) well.}}
\label{POLYMER}
\end{figure}

Collectively, the family of UNI rotors show hexatic arrangement, but an individual cell undergoes fast interchange between being a spinning circular cluster member and a straight-line traveler. Thus, the trajectory of a single particle looks like that of a circle swimmer interspersed with linear portions. Classification of these trajectories into either purely circular or purely linear is not possible. Hence, we shift the perspective of looking at the problem. We raise the following question: what fraction of time a particle spends in the system as a circle swimmer or as a linearly moving particle and how the competition between these two modes rely on the packing density of the cells. Our solution to the vastly complex nature of these tracks is to break them down into sub-tracks of fixed equal duration $t_o$. Figure \ref{POLYMER}a displays this segmentation on one representative trajectory each, taken from experiments and simulations. Each sub-track looks quite different from one another: ranging from highly circular, slightly curved to very linear. These variety of shapes resemble various conformations of a polymer, from tightly coiled to elongated anisotropic ones. We mapped the sub-tracks onto the statistics of two-dimensional passive polymers, treating the fixed duration $t_o$ as an

\noindent  effective contour length of the polymer Fig. \ref{POLYMER}b. The duration of all sub-trajectories, $t_o$, is chosen to be $80$ seconds because it is equal to the timescale of one full circle completed by a particle in a 2-rotor bound state (Fig. \ref{BOUND_STATES}b). We quantified the behavior of the polymer-like sub-trajectories using probability distributions of observables commonly associated with polymers, namely, radius of gyration $R_g$, end-to-end distance $R_{ee}$ and anisotropy. The different experimental datasets are pooled and averaged using a sliding window method where area fractions vary from $3\%-14\%$ (12 curves in Fig. \ref{POLYMER}c, d, e), each covering datasets of area fraction of $\pm 2\%$.

As packing fraction increases, the probability distributions of radius of gyration and end-to-end distance shift from sharp, low-value peaks-rotors trapped in tight vortex cores; to broad, right-shifted distributions reflecting increasingly stretched trajectories (Fig. \ref{POLYMER}c, d). An interesting detail gets captured by these two quantities, highlighted in (Fig. \ref{POLYMER}c, d) through gray bands in the background, close to low values of $R_g$ and $R_{ee}$. Sharp peaks are observed in the $< 5 \mu m$ region for both. Peaks at these low values of $R_g$ denote isolated spinning rotors (pure rotors), barely translating more than their body size ($\sim8 \mu m$). These peaks reduce with increasing area fraction due to the increasing probability of a rotor being near to a cluster and translating because of nearby flow. But peaks at small $R_{ee}$ tell a different story.

 These peaks capture two types of rotor behavior: (i) pure rotors, like in $R_g$ (ii) co-rotating rotors whose sub-track completes a single orbit.  Anisotropy of a polymer quantifies how non-circular or linear it is. Figure \ref{POLYMER}e shows a very interesting result. At the lowest area fraction ($3\%$, darkest blue curve), there is a peak with similar probabilities at both zero and 0.8. At low density, there are stable co-rotating clusters as well as linearly moving particles driven by the flow due to nearby vortices. As we go from $3\%$ to $8\%$ density, the peak near zero dies down, showing that the distribution shifts towards mostly linear tracks. Further increasing the density to $14\%$ shows, remarkably, that the peak near 0.8 starts to decrease and shift towards the left and the near-zero peak is absent too. The dynamics of collective motion at a high density of UNI rotors can be elaborated in the following manner: The near-zero peak in anisotropy which represents circular clusters is absent even though the hexatic bond-orientational order parameter is highest at high density (Fig. ~\ref{Hexagon}e). The peak at high anisotropy shifting towards left shows a decrease in linearity. Both these results are the consequence of the highly dynamic formation and rearrangement of the hexagonal clusters. As particles are very closely packed, the inter-particle separation comes close to the intrinsic length-scale required for cluster formation. Hence, many clusters form, break and then again form in different positions all over the system. So, we get a higher value of $\psi_6$. But these clusters are so transient that their circularity is not present in individual particle trajectories. Hence, the near-zero peak in anisotropy is absent. As soon as a particle leaves a cluster, its trajectory starts to look linear. In a highly packed scenario, it doesn't travel far before it is again captured by another cluster. This leads to a slightly left-shifted high anisotropy peak.

Figure \ref{POLYMER}(f-h) shows the same sub-trajectory polymer statistical analysis performed on the tracks of bead-swimmer particles obtained from simulations. The elongation of tracks with increasing area fraction is exhibited by the shifting of $R_{ee}$ and $R_g$ distributions to the right. This trend follows the experimental observations reasonably well. The near-zero peak in anisotropy (Fig. \ref{POLYMER}h) reduces with area fraction and the highest area fraction (maroon) curve shifts towards left; both observations found in experiments too (Fig. \ref{POLYMER}e). 

\subsection*{Traversing the space using spin-and-drift motion}
We have developed the analysis of sub-trajectories using polymer statistics as a tool to study chiral monolayer of active rotors which exhibits bimodal nature of circular orbits contrasted with linear tracks. The trajectory of an individual active rotor is characterized reasonably well when we equate them to be analogous to passive polymers. This tool can be extended by spanning across a range of sub-trajectory duration $t_o$, or making the passive polymer longer and longer. A single, isolated rotor barely translates or explores any space. However, at high packing density, it behaves as a spin-and-drift particle which switches between rotating in a cluster and getting propelled in a linear trajectory due to the fluid flow generated due to rotating vortices. Thus, the collective motion of UNI rotors makes them traverse a large space while exhibiting cell body rotation, bound state rotation and propulsion. Characterization of longer sub-trajectories helps to describe the extent of this movement and study it as a function of area fraction. Trajectories are again chopped up into parts of equal duration, radius of gyration and anisotropy are calculated and averaged, and this is repeated for $t_o=20 s$ to $t_o=400s$, incrementing the sub-trajectory duration by $20s$ at every step. 

\begin{figure}[H]
         \centering
         \includegraphics[width=\linewidth]{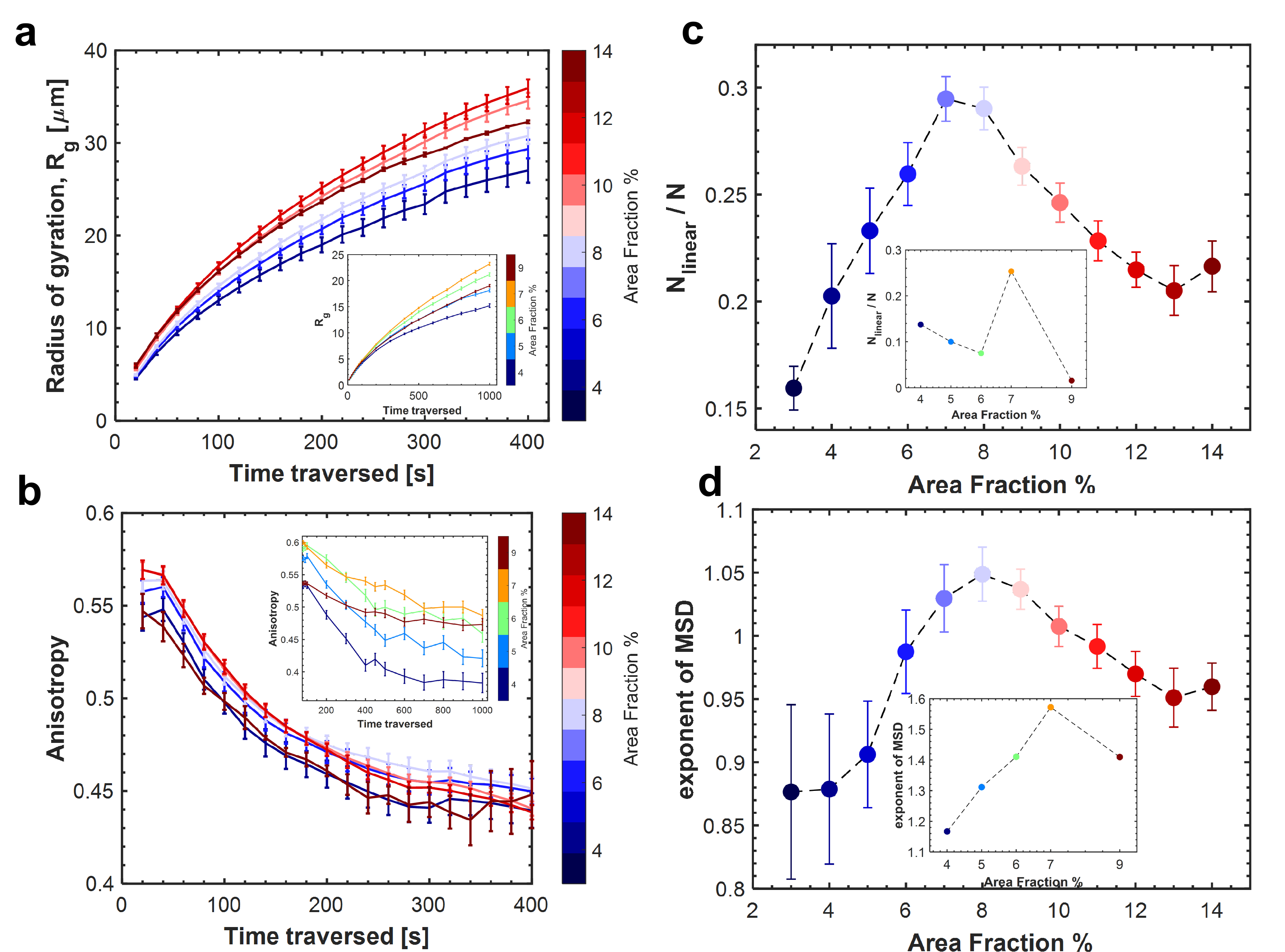}
         \caption{\textit{(a) Radius of gyration $R_g$ versus time traversed (taken as polymer length) for all area fractions. $R_g$ generally grows monotonically with area fraction, but at the highest experimental density ($14\%$, dark red) the curve falls between those for $10\%$ and $8\%$, as also seen in simulations (inset). This reflects frequent capture of linearly drifting particles by nearby clusters at high packing. (b) Sub-track anisotropy decreases with time traversed owing to the tortuous nature of tracks in this mixed circular–linear system and shows re-entrant behavior at high area fraction. (c) Fraction of linear trajectories, $N_{linear}/N$, versus area fraction, for full tracks. It peaks at $\sim7-8\%$ and drops considerably at the highest densities ($14\%$ in experiments, $9\%$ in simulations), in reasonable agreement with simulations (inset).  (d) MSD exponent $\alpha$ (MSD $\propto t^\alpha$) for highly linear tracks versus area fraction, highest at an intermediate $\sim8-10\%$ in experiments and at $7\%$ in simulations (inset).}}
                \label{TRAVEL}
    \end{figure}

Figure \ref{TRAVEL}a shows the radius of gyration $R_g$ calculated for all area fractions of collective active rotor system, with the length of polymer essentially equating to the time for which a particle has traversed. We find that on average, with increasing area fraction, $R_g$ and hence 

\noindent area covered by the particles during motion keeps growing monotonically. Interestingly, at the highest packing density explored experimentally ($14\%$, dark red curve), the curve shows a re-entrant quality and average $R_g$ at any track duration falls between that of $10\%$ and $8\%$. The same feature is reflected in simulations (inset, Fig. \ref{TRAVEL}a). This can be attributed to the constant capture of a linearly drifting particle by a nearby cluster at highly packed density. The re-entrant behavior is also exhibited by anisotropy (Fig. \ref{TRAVEL}b). Anisotropy of all the sub-tracks decrease in value as the track duration increases because a very short track is quite linear to begin with and becomes more complex in terms of its tortuosity, especially in our mixed circular and linear system.  

The most optimal area fraction achieved by the rotors for this long-lived transit across the entire system is determined using mean squared displacement analysis on whole trajectories which are highly linear. ``Highly linear" trajectories are simply chosen by plotting a histogram of end-to-end distance $R_{ee}$ and finding the bin center to the right of which $20\%$ of the distribution lies. Hence, highly linear trajectories in both experiments and simulations are top $20\%$ in terms of their end-to-end distance. We find that at around $7-8\%$ area fraction, the fraction of number of linear trajectories, $N_{linear}$ out of the total number N, is maximum (Fig. \ref{TRAVEL}c). It is matched reasonably well with the results seen in simulations (inset, Fig. \ref{TRAVEL}c). It is also to be noted how the fraction of highly linear tracks goes considerably low at the higher packing density ($14\%$ for experiments, $9\%$ for simulations). Now, the mean squared displacement analysis is performed on these linear tracks and the exponent of MSD, $\alpha$ (MSD $\propto t^\alpha$) is studied across all area fractions (Fig. \ref{TRAVEL}d). The value of $\alpha >1$ characterizes how superdiffusive a particle is. We find again that at an intermediate area fraction of $\approx 8-10 \%$, the exponent of MSD is highest. Similar trends are observed in simulations (inset, Fig. \ref{TRAVEL}d) with exponent of MSD highest at $7\%$ area fraction. Clearly, a very high packing density of rotors acts as a limiting factor for the capability of the collective active rotor system to traverse more region spatially. We have not taken the density to be so high as to cause steric hindrance among the cells during motion. We believe this limit comes out of the inherent nature of the dynamic switching between spinning and drifting at a very fast rate.

\section{Methods}

\subsection{Growth of Uniflagellated Chlamydomonas cells}

Experiments were performed using \textit{Chlamydomonas reinhardtii} strain uni1-1 \cite{UNI_1982}. For all experiments, cells were grown in Tris-Acetate-Phosphate (TAP) liquid medium at $25^oC$ under a 12 hour light and 12 hour dark diurnal cycle. The parent culture was inoculated with a colony on Day 0.  We observed the formation of cell clumps or palmelloids in the culture even in the log phase of growth. Dilution with fresh medium helped resolve this issue. Cells deplete acetate within 24 hours \cite{acetate_chlamy}. Supplementing culture with fresh media keeps carbon supply constant and maintains cells in balanced growth. On Day 3, an aliquot of the parent culture was mixed 1:1 (v/v) with fresh TAP medium to yield ``Dilution 1”. On Day 4, Dilution 1 was similarly diluted 1:1 with fresh TAP to yield ``Dilution 2”. The parent culture was observed on Day 4; Dilution 1 was observed on Days 4 and 5; and Dilution 2 was observed on Days 5 and 6. Prior to imaging, 1.5 ml of culture was transferred to a micro-centrifuge tube and allowed to stand vertically, undisturbed, for 30 minutes to permit gravitational sedimentation of palmelloids or cell clumps. Sequential fractions were then collected from the top: five fractions of $300 \mu l$ each (Fractions 1–5), to obtain different concentrations of culture for experiments. Each fraction was immediately centrifuged at 300 rcf for 2 minutes; $280 \mu l$ of supernatant was aspirated, and the pellet was resuspended in the remaining $\sim 20 \mu l$. Further higher concentrations of cells were achieved by pooling Fractions 1-5 from 4-5 tubes and centrifuged at 300 rcf for 4 minutes. Another method to achieve even higher concentration ($\sim 13-14\%$ area fraction of monolayer in the observation chamber) is to inoculate 50 mL TAP media with 2 ml culture from the parent culture, let it grow for 2 days, then centrifuge 10 ml of this culture to get a dense pellet of cells. The high volume of culture ensures the acetate in the medium is not exhausted.

\subsection{Observation chamber and optical microscopy}

All imaging was performed on an inverted microscope (Olympus IX83) placed under red light illumination ($>610 nm$) to prevent adhesion of flagella \cite{Adhesion_flagella} and phototactic response of CR \cite{sineshchekov2002two}. Samples were loaded into polydimethylsiloxane (PDMS) chambers of approximately $200 \mu m$ height. Prior to sample preparation, coverslips were coated with a polyacrylamide brush to prevent cell adhesion to the glass surface \cite{acrylamidecoating}. Flagellar and swimming dynamics were captured using a 60x phase objective (Olympus, 1.25 NA, UPlanFL N, Ph3) coupled to a high-speed CMOS camera (Phantom Miro C110, Vision Research, pixel size = $5.6 \mu m$). Three distinct acquisition modes were used depending on the phenomenon of interest:
(i) Flow field at 100 fps, (ii) Body rotation at 500 fps, and (iii) Flagellar beating waveform at 1000 fps. The collective motion of algal rotors was recorded for approximately 10 minutes at 10 frames per second using an EMCCD camera (Andor iXon Ultra 888) at 20× magnification (Olympus, 0.40 NA, Ach N) using brightfield microscopy. The image acquisition interface was the software Micro-manager \cite{Micro_manager}. Spinning direction of sedimented cells at the coverslip is anticlockwise; this is the bottom wall. Cells at the top wall spin opposite in clockwise direction when viewed with the microscope but are consistent regarding the normal pointing from the wall to the fluid. We image at the bottom wall hence our cells rotate anticlockwise.

\subsection{Simulation model}

In the simulations, we consider a suspension of chiral microswimmers immersed in an explicit hydrodynamic solvent. Each swimmer is represented by a rigid spherical body of diameter $\sigma$, mass $M$, and moment of inertia $I=M\sigma^2/10$. While the solvent dynamics are three-dimensional within a quasi-2D simulation box, the translational motion of the swimmers is restricted to the $xy$-plane, and their rotational motion is restricted to rotations about the $z$-axis. Rather than explicitly resolving the flagellar geometry and its time-dependent beating dynamics, we represent the net effect of flagellar activity through a spatially separated pair of equal and opposite forces acting on the swimmer body and the surrounding solvent (Fig.~\ref{FLOWFIELD_ONE}c)~\cite{Self_propulsion_rotors_Fily}.

The position and orientation of swimmer are specified by its center-of-mass position and a body-fixed unit vector defined by the instantaneous orientation angle. We introduce a virtual flagellar tip located at distance $l=1.6\sigma$ from the center-of-mass. The virtual flagellum is rigidly associated with the swimmer orientation but has no independently resolved degrees of freedom. An active force $F=2000k_BT/\sigma$ is applied on the swimmer body at an angle $\phi=60^\circ$ w.r.t. its orientation. An equal and opposite force is exerted on the solvent at the virtual flagellar tip. The active force on the swimmer is accompanied by a torque, which is balanced by the torque exerted on the solvent by the reaction force at the virtual flagellar tip. Consequently, the active forcing neither injects net linear momentum nor net angular momentum into the combined swimmer--solvent system.

The solvent is modeled using an angular-momentum-conserving variant of multiparticle collision (MPC) dynamics~\cite{noguchi2008transport,das2019colloidal,qi2020rheotaxis}, a particle-based mesoscale simulation technique that naturally incorporates hydrodynamic interactions and thermal fluctuations. During the streaming step, the solvent particles propagate according to their velocities and the forces arising from active flagellar propulsion. In the collision step, momentum is exchanged locally among solvent particles within collision cells. The translational and rotational degrees of freedom of the rigid swimmer bodies are coupled to the solvent through momentum exchange at the swimmer--solvent interface, allowing both the hydrodynamic force and torque on each swimmer to be resolved explicitly. The collision cell size $a$, the solvent particle mass $m$, and the thermal energy $k_{\mathrm B}T$ are chosen as the fundamental units of length, mass, and energy, respectively, which yields the characteristic time scale $t_0=\sqrt{ma^2/k_{\mathrm B}T}$. The MPC collision angle and collision time interval are set to $\alpha=130^\circ$ and $h=0.01t_0$, respectively. The average number of solvent particles per collision cell is taken to be $\langle N_{\mathrm c}\rangle=20$. The swimmer diameter is $\sigma=5a$ and the mass is determined by imposing the condition of neutral buoyancy, such that $M = (\pi/6)\langle N_{\mathrm c}\rangle m\sigma^3/a^3$. The translational and rotational dynamics of the rigid swimmer bodies are governed by Newton's and Euler's equations of motion~\cite{theers2016modeling,qi2020rheotaxis}, and are integrated using the velocity Verlet algorithm with a time step $\Delta t = 0.01t_0$.

\subsection{Determination of experimental flow fields}

Raw images were processed in Fiji \cite{Fiji} by applying intensity thresholding and binary dilation. Cell centroids were then determined from the processed images using the regionprops function in MATLAB \cite{MATLAB}. Tracer particle displacements between consecutive frames (inter-frame interval: 10 ms) were computed in the laboratory frame using standard MATLAB particle-tracking routines \cite{tracking_dufresne}. The base of the flagellum (major axis vertex) was identified manually by clicking on each cell in every 10th frame. A MATLAB routine was written to construct the cell’s major axis as the line connecting the centroid to the flagellar base, and to compute the angle between this axis and the positive x-axis. Orientation angles for all intermediate frames were obtained by linear interpolation. Velocity vectors from multiple beat cycles were translated and rotated into a common body-fixed coordinate system in which the cell’s major axis points along the positive x-axis (flagellar base to the right). The transformed velocity vectors were binned onto a regular grid of mesh size 1.95 µm × 1.95 µm, and the mean velocity at each grid point was computed. The resulting field was smoothed using a 5 × 5 averaging filter. Streamlines were visualised using the streamslice function in MATLAB (Fig. \ref{FLOWFIELD_ONE} d,e).

\subsection{Optical trapping of UNI cells}
We used optical tweezers (near-IR, $\lambda$=1064 nm) to capture single UNI cells and bring them within the range of hydrodynamic interactions ($20 \mu m$ of another cell to study the bound state formation (Fig. \ref{BOUND_STATES} b, c). The IR laser is focused on the sample using 100x objective (Olympus, 1.3 NA, UPlanFL N) to ensure a well-aligned laser spot. The power was set at a low power of $250$ mW to ensure we hold the chlamy cell without causing it harm. If we increase the power even by $50-100$ mW the cells respond with a shock and shed both their flagella and are rendered lifeless.  

\subsection{Image processing algorithm to track individual particles}

Images were pre-processed sequentially in Fiji. Background was subtracted using a rolling-ball algorithm with a radius of 50 pixels. The image was then binarised, and any holes within segmented objects were filled. To separate cells in near-contact, a watershed algorithm was applied to the binary stack in MATLAB, using an h-minima threshold of 3 and a disk-shaped structuring element of radius 1. Cell tracking was performed on the processed binary stack using the TrackMate plugin in Fiji \cite{Trackmate}. The binary thresholding detector was used for spot detection, which reliably identifies cells in binarised images. To exclude palmelloids and cell aggregates from the analysis, detected spots were filtered by area to retain only those consistent with single cells. Trajectories were constructed using the Simple LAP Tracker within Trackmate plugin with the following parameters: a maximum linking distance of $20 \mu m$, a maximum gap-closing distance of $20 \mu m$, and a maximum gap of 4 seconds. The resulting tracks were exported and imported into MATLAB for further analysis.

\subsection{Colour-coded projection to visualize clusters}
To show particle motion and its timing in a single image, we made temporally color-coded standard-deviation (SD) projections from time-lapse images using a custom MATLAB script (Fig. \ref{N_Particle} c). 30 consecutive frames end up in one overlapping projection. Every pixel (x, y) was handled as a 30-point intensity time series $I_k(x, y)$, k = 1, …, 30. From this we computed the temporal mean $\mu (x, y)$ and the SD $\sigma(x, y) = [⟨(I_k - \mu)^2⟩]^{1/2}$. Pixels belonging to the static background therefore have near-zero SD, while pixels crossed by moving objects have high SD. To encode when intensity changes happened, each frame position k was given a color $c_k$ from a sequential 30-step colormap [blue to yellow]. Each pixel's color was then set to the weighted average $C(x, y) = \sum_k w_k c_k / \sum_k w_k$, with weights equal to the squared deviation from the mean, $w_k = (I_k - \mu)^2$. This makes each pixel's color reflect the time when its intensity departed most strongly from the mean. The brightness of each pixel was set by its SD: the SD map was normalized to its maximum within the window and compressed with a gamma of 2, $(\sigma/\sigma_{max})^{1/2}$. This compression boosts weaker motion signals relative to the brightest features. The final RGB image, $C·(\sigma/\sigma_{max})^{1/2}$ shows stationary regions as dark, Moving objects as colored trails, and the color gradient along each trail shows the direction and sequence of motion over the 30-frame window ($30$ x $\Delta t(=0.4s) = 12 s$).

\subsection{Calculation of hexatic bond-orientational order parameter}
 We quantified the structural order of the rotor assemblies from particle centroid positions using local hexatic bond-orientational order parameter $\psi_6$. In each frame, we found nearest neighbours by Delaunay triangulation of the centroid positions. Two particles were counted as neighbours if they shared a Delaunay edge. For each particle j with $N_j$ Delaunay neighbours, we computed the local six-fold bond-orientational order parameter as $|\psi_{6,j}| = | (1/N_j) \sum_k exp^{(i6 \theta_{jk})} |$, where $\theta_{jk}$ is the angle of the bond from particle j to neighbor k, measured from the x-axis. $|\psi_{6,j}|$ equals 1 for a perfect hexagonal arrangement of neighbors and approaches 0 for disordered surroundings. Near the image boundary the triangulation produces spurious neighbors, so $|\psi_6|$ was computed only for particles more than $3 \mu m$ from all four edges of the field of view. $|\psi_{6,j}|$ of all particles across all frames of a video was averaged to obtain a mean $|\psi_6|$ for that dataset.

\subsection*{Calculation of cluster lifetime}

The structural stability of co-rotating clusters was quantified by monitoring changes in their interparticle separations. For each cluster size $N$, a reference configuration was constructed using the characteristic interparticle separation obtained from the first peak of the radial distribution function, averaged over the first 100 trajectory frames. Deviations from this configuration were measured using the normalized geometric deviation
\begin{equation}
G_{\mathrm{norm}}(t)= \sqrt{\frac{\sum_{i<j}\left[d_{ij}(t)-d_{ij}^{\mathrm{ref}}\right]^2}{\sum_{i<j}\left[d_{ij}^{\mathrm{ref}}\right]^2}},
\end{equation}
where $d_{ij}(t)$ is the instantaneous separation between swimmers $i$ and $j$, and $d_{ij}^{\mathrm{ref}}$ is their corresponding reference separation. The summations include all $N(N-1)/2$ distinct particle pairs.

A cluster was considered intact as long as $G_{\mathrm{norm}}(t)$ remained below a prescribed threshold $G_{\mathrm{c}}(N)$. The breakup time was
identified as the first time at which $G_{\mathrm{norm}}(t)\geq G_{\mathrm{c}}(N)$. Since different cluster geometries exhibit different
levels of structural fluctuations arising from their hydrodynamic interactions, the thresholds were chosen separately for each cluster size. These were verified against simulation movies to distinguish fluctuations of stable co-rotating configurations from actual structural breakup. The resulting thresholds were $0.62$, $0.52$, $0.40$, $0.30$, $0.40$, $0.43$, and $0.40$ for $N=2$--$8$, respectively.

\section{Discussion}
To summarize, we have shown that uniflagellar \textit{Chlamydomonas reinhardtii} cells are active rotors that barely show translation motion in insolation but develop emergent motion of ``spin and drift'' collectively.
This emergence is hierarchical in nature in the sense that a torque free algal rotor generates a pair of counter-rotating vortices, and a neighboring cell caught in the outer vortex orbits opposite to the cells' own spin, thus forming a bound pair. The cell separation within a pair is about two times flagellar length, a characteristic length scales whose multiples show up as peaks in radial distribution function and the vorticity structure factor of the cell suspensions. Clusters continually exchange members, so each cell alternates between orbiting (spin) and drifting toward the next cluster (drift), and transport depends non-monotonically on density: sub-trajectory extent, the fraction of linear tracks and their MSD exponent all peak at intermediate area fractions of $7–10\%$, where drift and recapture are balanced. These trajectory-level results match the coarse-grained picture of Eisenmann et al. \cite{arxiv_2026}, who report that these chiral suspensions shows a percolation threshold near $8\%$ which coincides with a maxima in odd diffusivity. Drift is longest when clusters are numerous enough to advect cells often but not yet connected into a spanning network that recaptures them, giving a microscopic origin for the ensemble-level transport they observe.

Spin-and-drift dynamics echo search strategies seen across biological scales. Many foragers neither cruise continuously nor wait in ambush. Instead, they alternate pauses, during which they scan for prey, with repositioning moves into unscanned territory \cite{Search_Strategies}. Intermittent-search theory formalizes this: alternating a local, reactive phase with fast, non-reactive relocation shortens the time to find randomly placed targets \cite{Levy_strategies, Intermitten_ABP}. In UNI rotors, the two phases are not programmed by individual cells but emerge from interactions. Orbiting within a cluster keeps a cell local, drift relocates it, and density alone sets the balance between them. This mirrors E. coli in structured media, where geometry rather than a change in behavioral program turns run-and-tumble into hop-and-trap \cite{Bacteria_motility_confined}. Physically, our results point to a simple design principle: a torque-free rotor with an asymmetric force distribution generates counter-rotating flows, which produce bound states with an intrinsic length scale and, at finite density, emergent translation. This design principle can easily transfer to synthetic systems as well. Self-actuated microrotors in microfluidic devices could use density alone as a control knob to switch between localized stirring at low density, maximal mixing and transport at intermediate density, and trapping at high density, without external fields or channel patterning.

\section{Acknowledgements}
\begin{acknowledgments}
S.S., P.S. and P.V.B. thank Susan Dutcher for the gift of the algal strain uni1-1 and for advice on its culture conditions; Sriram Ramaswamy, Rahul Pandit and Debasmita Mondal for their valuable discussions;  Debasmita Mondal for sharing the PTV codes; and the
ANRF Grant No. CRG/2022/000724 and the CSIR Grant No.
03WS(008)/2023-24/EMR-II/ASPIRE for providing the support to carry out the experiments. S.D. acknowledges the generous financial support by ANRF India (File Number: ANRF/IRG/2024/000482/PS) and IISc startup grant.

\end{acknowledgments}

\bibliography{mybiblio}

@article{noguchi2008transport,
  title={Transport coefficients of off-lattice mesoscale-hydrodynamics simulation techniques},
  author={Noguchi, Hiroshi and Gompper, Gerhard},
  journal={Physical Review E—Statistical, Nonlinear, and Soft Matter Physics},
  volume={78},
  number={1},
  pages={016706},
  year={2008},
  publisher={APS}
}

@article{das2019colloidal,
  title={Colloidal swimmers near curved and structured walls},
  author={Das, S and Cacciuto, A},
  journal={Soft matter},
  volume={15},
  number={41},
  pages={8290--8301},
  year={2019},
  publisher={The Royal Society of Chemistry}
}

@article{qi2020rheotaxis,
  title={Rheotaxis of spheroidal squirmers in microchannel flow: Interplay of shape, hydrodynamics, active stress, and thermal fluctuations},
  author={Qi, Kai and Annepu, Hemalatha and Gompper, Gerhard and Winkler, Roland G},
  journal={Physical review research},
  volume={2},
  number={3},
  pages={033275},
  year={2020},
  publisher={APS}
}

@article{theers2016modeling,
  title={Modeling a spheroidal microswimmer and cooperative swimming in a narrow slit},
  author={Theers, Mario and Westphal, Elmar and Gompper, Gerhard and Winkler, Roland G},
  journal={Soft Matter},
  volume={12},
  number={35},
  pages={7372--7385},
  year={2016},
  publisher={The Royal Society of Chemistry}
}

@article{hyperuniform,
author = {Mingji Huang  and Wensi Hu  and Siyuan Yang  and Quan-Xing Liu  and H. P. Zhang },
title = {Circular swimming motility and disordered hyperuniform state in an algae system},
journal = {Proceedings of the National Academy of Sciences},
volume = {118},
number = {18},
pages = {e2100493118},
year = {2021},
doi = {10.1073/pnas.2100493118},
}

@Article{Colloidal_rods,
author={Mecke, Joscha
and Gao, Yongxiang
and Ram{\'i}rez Medina, Carlos A.
and Aarts, Dirk G.A.L.
and Gompper, Gerhard
and Ripoll, Marisol},
title={Simultaneous emergence of active turbulence and odd viscosity in a colloidal chiral active system},
journal={Communications Physics},
year={2023},
month={Nov},
day={11},
volume={6},
number={1},
pages={324},
issn={2399-3650},
doi={10.1038/s42005-023-01442-3},
url={https://doi.org/10.1038/s42005-023-01442-3}}

@article{Flocking,
  title = {Collective Behavior of Chiral Active Matter: Pattern Formation and Enhanced Flocking},
  author = {Liebchen, Benno and Levis, Demian},
  journal = {Phys. Rev. Lett.},
  volume = {119},
  issue = {5},
  pages = {058002},
  numpages = {5},
  year = {2017},
  month = {Aug},
  publisher = {American Physical Society},
  doi = {10.1103/PhysRevLett.119.058002}}

@Article{Magnetic_rollers,
author={Kokot, Ga{\v{s}}per
and Snezhko, Alexey},
title={Manipulation of emergent vortices in swarms of magnetic rollers},
journal={Nature Communications},
year={2018},
month={Jun},
day={14},
volume={9},
number={1},
pages={2344},
issn={2041-1723},
doi={10.1038/s41467-018-04765-w},
url={https://doi.org/10.1038/s41467-018-04765-w}}

@Article{Model_CircleSwimmer,
author={Ventrella, Francesco Michele
and Boffetta, Guido
and Cencini, Massimo
and De Lillo, Filippo},
title={Modeling straight and circle swimmers: from single swimmer to collective motion},
journal={The European Physical Journal E},
year={2024},
month={Nov},
day={18},
volume={47},
number={11},
pages={65},
issn={1292-895X},
doi={10.1140/epje/s10189-024-00458-z},
url={https://doi.org/10.1140/epje/s10189-024-00458-z}}

@article{Drafting,
doi = {10.1088/0953-8984/16/38/023},
url = {https://doi.org/10.1088/0953-8984/16/38/023},
year = {2004},
month = {sep},
publisher = {},
volume = {16},
number = {38},
pages = {S4085},
author = {Michael Reichert and Holger Stark},
title = {Circling particles and drafting in optical vortices},
journal = {Journal of Physics: Condensed Matter}}

@Article{CS_to_turbulence,
author={L{\"o}wen, Hartmut},
title={Chirality in microswimmer motion: From circle swimmers to active turbulence},
journal={The European Physical Journal Special Topics},
year={2016},
month={Nov},
day={01},
volume={225},
number={11},
pages={2319-2331},
issn={1951-6401},
doi={10.1140/epjst/e2016-60054-6},
url={https://doi.org/10.1140/epjst/e2016-60054-6}}

@article{CS_motors,
  title = {Diffusive behaviors of circle-swimming motors},
  author = {Marine, Nathan A. and Wheat, Philip M. and Ault, Jesse and Posner, Jonathan D.},
  journal = {Phys. Rev. E},
  volume = {87},
  issue = {5},
  pages = {052305},
  numpages = {10},
  year = {2013},
  month = {May},
  publisher = {American Physical Society},
  doi = {10.1103/PhysRevE.87.052305}}

@article{Chiral_squirmers,
  title = {Hydrodynamics of chiral squirmers},
  author = {Burada, P. S. and Maity, R. and J{\"u}licher, F.},
  journal = {Phys. Rev. E},
  volume = {105},
  issue = {2},
  pages = {024603},
  numpages = {8},
  year = {2022},
  month = {Feb},
  publisher = {American Physical Society},
  doi = {10.1103/PhysRevE.105.024603},
  url = {https://link.aps.org/doi/10.1103/PhysRevE.105.024603}}

@article{Dancing_Volvox,
  title = {Dancing Volvox: Hydrodynamic Bound States of Swimming Algae},
  author = {Drescher, Knut and Leptos, Kyriacos C. and Tuval, Idan and Ishikawa, Takuji and Pedley, Timothy J. and Goldstein, Raymond E.},
  journal = {Phys. Rev. Lett.},
  volume = {102},
  issue = {16},
  pages = {168101},
  numpages = {4},
  year = {2009},
  month = {Apr},
  publisher = {American Physical Society},
  doi = {10.1103/PhysRevLett.102.168101},
  url = {https://link.aps.org/doi/10.1103/PhysRevLett.102.168101}}

@article{Self_propulsion_rotors_Fily,
    author = {Fily, Yaouen and Baskaran, Aparna and Marchetti, M. Cristina},
    title = {Cooperative self-propulsion of active and passive rotors},
    journal = {Soft Matter},
    volume = {8},
    number = {10},
    pages = {3002-3009},
    year = {2012},
    month = {03},
    issn = {1744-683X},
    doi = {10.1039/c2sm06952k},
    url = {https://doi.org/10.1039/c2sm06952k}}

@article{Chiral_rotors_chemotaxis,
    author = {Maity, Ruma and Shakya, Ruby and Thakur, Snigdha and Burada, P. S.},
    title = {Active chiral rotors: Hydrodynamics and chemotaxis},
    journal = {Physics of Fluids},
    volume = {38},
    number = {7},
    pages = {078131},
    year = {2026},
    month = {07},
    issn = {1070-6631},
    doi = {10.1063/5.0335031},
    url = {https://doi.org/10.1063/5.0335031}}

@article{Marangoni,
    author = {Borno, Sabera
M. and Khisa, Robin and Zarin, Israt H. and Mahmud, Md Hasan and Brubaker, Nicholas D. and Hayward, Ryan C. and Tanjeem, Nabila},
    title = {Synchronized
Circular Motion of Optically Confined
Marangoni Microswimmers},
    journal = {Langmuir},
    volume = {41},
    number = {41},
    pages = {28052-28061},
    year = {2025},
    month = {10},
    issn = {0743-7463},
    doi = {10.1021/acs.langmuir.5c03906},
    url = {https://doi.org/10.1021/acs.langmuir.5c03906}}

@Article{Odd_viscosity,
author={Banerjee, Debarghya
and Souslov, Anton
and Abanov, Alexander G.
and Vitelli, Vincenzo},
title={Odd viscosity in chiral active fluids},
journal={Nature Communications},
year={2017},
month={Nov},
day={17},
volume={8},
number={1},
pages={1573},
issn={2041-1723},
doi={10.1038/s41467-017-01378-7},
url={https://doi.org/10.1038/s41467-017-01378-7}}

@article{Bubble,
    author = {Caprini, Lorenzo and Marini Bettolo Marconi, U.},
    title = {Bubble phase induced by odd interactions in chiral systems},
    journal = {The Journal of Chemical Physics},
    volume = {162},
    number = {16},
    pages = {161101},
    year = {2025},
    month = {04},
    issn = {0021-9606},
    doi = {10.1063/5.0262594},
    url = {https://doi.org/10.1063/5.0262594}}

@Article{Whorls,
author={Bililign, Ephraim S.
and Balboa Usabiaga, Florencio
and Ganan, Yehuda A.
and Poncet, Alexis
and Soni, Vishal
and Magkiriadou, Sofia
and Shelley, Michael J.
and Bartolo, Denis
and Irvine, William T. M.},
title={Motile dislocations knead odd crystals into whorls},
journal={Nature Physics},
year={2022},
month={Feb},
day={01},
volume={18},
number={2},
pages={212-218},
issn={1745-2481},
doi={10.1038/s41567-021-01429-3},
url={https://doi.org/10.1038/s41567-021-01429-3}}

@Article{Living_Chiral_Crystals,
author={Tan, Tzer Han
and Mietke, Alexander
and Li, Junang
and Chen, Yuchao
and Higinbotham, Hugh
and Foster, Peter J.
and Gokhale, Shreyas
and Dunkel, J{\"o}rn
and Fakhri, Nikta},
title={Odd dynamics of living chiral crystals},
journal={Nature},
year={2022},
month={Jul},
day={01},
volume={607},
number={7918},
pages={287-293},
issn={1476-4687},
doi={10.1038/s41586-022-04889-6},
url={https://doi.org/10.1038/s41586-022-04889-6}}

@article{Active_spinner_materials,
author = {Koohee Han  and Gašper Kokot  and Shibananda Das  and Roland G. Winkler  and Gerhard Gompper  and Alexey Snezhko },
title = {Reconfigurable structure and tunable transport in synchronized active spinner materials},
journal = {Science Advances},
volume = {6},
number = {12},
pages = {eaaz8535},
year = {2020},
doi = {10.1126/sciadv.aaz8535}}

@article{Soft_active,
  title = {Hydrodynamics of soft active matter},
  author = {Marchetti, M. C. and Joanny, J. F. and Ramaswamy, S. and Liverpool, T. B. and Prost, J. and Rao, Madan and Simha, R. Aditi},
  journal = {Rev. Mod. Phys.},
  volume = {85},
  issue = {3},
  pages = {1143--1189},
  numpages = {0},
  year = {2013},
  month = {Jul},
  publisher = {American Physical Society},
  doi = {10.1103/RevModPhys.85.1143},
  url = {https://link.aps.org/doi/10.1103/RevModPhys.85.1143}}

@article{Chiral_Active_Matter,
doi = {10.1209/0295-5075/ac8f69},
url = {https://doi.org/10.1209/0295-5075/ac8f69},
year = {2022},
month = {sep},
publisher = {EDP Sciences, IOP Publishing and Società Italiana di Fisica},
volume = {139},
number = {6},
pages = {67001},
author = {Liebchen, Benno and Levis, Demian},
title = {Chiral active matter},
journal = {Europhysics Letters}}

@article{Hydro_swimming,
doi = {10.1088/0034-4885/72/9/096601},
url = {https://doi.org/10.1088/0034-4885/72/9/096601},
year = {2009},
month = {aug},
publisher = {},
volume = {72},
number = {9},
pages = {096601},
author = {Lauga, Eric and Powers, Thomas R},
title = {The hydrodynamics of swimming microorganisms},
journal = {Reports on Progress in Physics}}

@Article{Plane-confined_rotors,
author={Lushi, Enkeleida
and Vlahovska, Petia M.},
title={Periodic and Chaotic Orbits of Plane-Confined Micro-rotors in Creeping Flows},
journal={Journal of Nonlinear Science},
year={2015},
month={Oct},
day={01},
volume={25},
number={5},
pages={1111-1123},
issn={1432-1467},
doi={10.1007/s00332-015-9254-9},
url={https://doi.org/10.1007/s00332-015-9254-9}}

@Article{Magnetized_disks,
author={Grzybowski, Bartosz A.
and Stone, Howard A.
and Whitesides, George M.},
title={Dynamic self-assembly of magnetized, millimetre-sized objects rotating at a liquid--air interface},
journal={Nature},
year={2000},
month={Jun},
day={01},
volume={405},
number={6790},
pages={1033-1036},
issn={1476-4687},
doi={10.1038/35016528},
url={https://doi.org/10.1038/35016528}}

@Article{Odd_free_flows,
author={Soni, Vishal
and Bililign, Ephraim S.
and Magkiriadou, Sofia
and Sacanna, Stefano
and Bartolo, Denis
and Shelley, Michael J.
and Irvine, William T. M.},
title={The odd free surface flows of a colloidal chiral fluid},
journal={Nature Physics},
year={2019},
month={Nov},
day={01},
volume={15},
number={11},
pages={1188-1194},
issn={1745-2481},
doi={10.1038/s41567-019-0603-8},
url={https://doi.org/10.1038/s41567-019-0603-8}}

@article{Arrested_phase,
  title = {Arrested phase separation in chiral fluids of colloidal spinners},
  author = {Massana-Cid, Helena and Levis, Demian and Hern{\'a}ndez, Ra{\'u}l Josu{\'e} Hern{\'a}ndez and Pagonabarraga, Ignacio and Tierno, Pietro},
  journal = {Phys. Rev. Res.},
  volume = {3},
  issue = {4},
  pages = {L042021},
  numpages = {6},
  year = {2021},
  month = {Nov},
  publisher = {American Physical Society},
  doi = {10.1103/PhysRevResearch.3.L042021},
  url = {https://link.aps.org/doi/10.1103/PhysRevResearch.3.L042021}}

@article{Percolation,
    author = {Kushwaha, Pragya and Maity, Sayan and Menon, Anjaly and Chelakkot, Raghunath and Chikkadi, Vijayakumar},
    title = {Percolation of nonequilibrium assemblies of colloidal particles in active chiral liquids},
    journal = {Soft Matter},
    volume = {20},
    number = {24},
    pages = {4699-4706},
    year = {2024},
    month = {06},
    issn = {1744-683X},
    doi = {10.1039/d4sm00305e}}

@article{Bacteria_2D_crystals,
  title = {Fast-Moving Bacteria Self-Organize into Active Two-Dimensional Crystals of Rotating Cells},
  author = {Petroff, Alexander P. and Wu, Xiao-Lun and Libchaber, Albert},
  journal = {Phys. Rev. Lett.},
  volume = {114},
  issue = {15},
  pages = {158102},
  numpages = {6},
  year = {2015},
  month = {Apr},
  publisher = {American Physical Society},
  doi = {10.1103/PhysRevLett.114.158102},
  url = {https://link.aps.org/doi/10.1103/PhysRevLett.114.158102}}

@article{Odd_diffusivity,
  title = {Odd Diffusivity of Chiral Random Motion},
  author = {Hargus, Cory and Epstein, Jeffrey M. and Mandadapu, Kranthi K.},
  journal = {Phys. Rev. Lett.},
  volume = {127},
  issue = {17},
  pages = {178001},
  numpages = {6},
  year = {2021},
  month = {Oct},
  publisher = {American Physical Society},
  doi = {10.1103/PhysRevLett.127.178001},
  url = {https://link.aps.org/doi/10.1103/PhysRevLett.127.178001}}

@article{UNI_1982,
title = {Uniflagellar mutants of chlamydomonas: Evidence for the role of basal bodies in transmission of positional information},
journal = {Cell},
volume = {29},
number = {3},
pages = {745-753},
year = {1982},
issn = {0092-8674},
doi = {https://doi.org/10.1016/0092-8674(82)90436-6},
url = {https://www.sciencedirect.com/science/article/pii/0092867482904366},
author = {Bessie Huang and Zenta Ramanis and Susan K. Dutcher and David J.L. Luck}}

@article{arxiv_2026,
title = {Chirality inversion and odd transport in a suspension of living rotors},
journal = {arxiv},
year = {2026},
issn = {2610.41016},
url = {https://arxiv.org/abs/2610.41016},
author = {Eisenmann, Isabelle and Cosme, Pedro and van Sterkenburg, Hannah and Franca, Hugo and Seguy, Titouan and Tatulea-Codrean, Maria and Jalaal, Maziyar}}

@article{Chiral_LJ_fluid,
  title = {Phase Coexistence and Edge Currents in the Chiral Lennard-Jones Fluid},
  author = {Caporusso, Claudio B. and Gonnella, Giuseppe and Levis, Demian},
  journal = {Phys. Rev. Lett.},
  volume = {132},
  issue = {16},
  pages = {168201},
  numpages = {6},
  year = {2024},
  month = {Apr},
  publisher = {American Physical Society},
  doi = {10.1103/PhysRevLett.132.168201},
  url = {https://link.aps.org/doi/10.1103/PhysRevLett.132.168201}}

@article{Active_colloids,
doi = {10.1088/0953-8984/28/25/253001},
url = {https://doi.org/10.1088/0953-8984/28/25/253001},
year = {2016},
month = {may},
publisher = {IOP Publishing},
volume = {28},
number = {25},
pages = {253001},
author = {Zöttl, Andreas and Stark, Holger},
title = {Emergent behavior in active colloids},
journal = {Journal of Physics: Condensed Matter}}

@article{clustering_PS_spinners,
  title = {Hydrodynamic clustering and emergent phase separation of spherical spinners},
  author = {Shen, Zaiyi and Lintuvuori, Juho S.},
  journal = {Phys. Rev. Res.},
  volume = {2},
  issue = {1},
  pages = {013358},
  numpages = {7},
  year = {2020},
  month = {Mar},
  publisher = {American Physical Society},
  doi = {10.1103/PhysRevResearch.2.013358},
  url = {https://link.aps.org/doi/10.1103/PhysRevResearch.2.013358}}

@Article{Hyperuniform_vortex_rotor,
author={Oppenheimer, Naomi
and Stein, David B.
and Zion, Matan Yah Ben
and Shelley, Michael J.},
title={Hyperuniformity and phase enrichment in vortex and rotor assemblies},
journal={Nature Communications},
year={2022},
month={Feb},
day={10},
volume={13},
number={1},
pages={804},
issn={2041-1723},
doi={10.1038/s41467-022-28375-9},
url={https://doi.org/10.1038/s41467-022-28375-9}}

@article{Binary_microrotors,
  title = {Collective Dynamics in a Binary Mixture of Hydrodynamically Coupled Microrotors},
  author = {Yeo, Kyongmin and Lushi, Enkeleida and Vlahovska, Petia M.},
  journal = {Phys. Rev. Lett.},
  volume = {114},
  issue = {18},
  pages = {188301},
  numpages = {5},
  year = {2015},
  month = {May},
  publisher = {American Physical Society},
  doi = {10.1103/PhysRevLett.114.188301},
  url = {https://link.aps.org/doi/10.1103/PhysRevLett.114.188301}}

@article{E_coli_swimright,
  author = {DiLuzio, Willow R and Turner, Linda and Mayer, Michael and Garstecki, Piotr and Weibel, Douglas B and Berg, Howard C and Whitesides, George M},
  title = {Escherichia coli swim on the right-hand side},
  journal = {Nature},
  shortjournal = {Nature},
  year = {2005},
  volume = {435},
  number = {7046},
  pages = {1271--1274},
  doi = {10.1038/nature03660},
  pmid = {15988531},
  issn = {1476-4687}}

@article{array_sperm_cells,
  author = {Riedel, Ingmar H and Kruse, Karsten and Howard, Jonathon},
  title = {A self-organized vortex array of hydrodynamically entrained sperm cells},
  journal = {Science (New York, N.Y.)},
  shortjournal = {Science},
  year = {2005},
  volume = {309},
  number = {5732},
  pages = {300--303},
  doi = {10.1126/science.1110329},
  pmid = {16002619},
  issn = {1095-9203}}

@article{Swimming_in_circles,
  author = {Lauga, Eric and DiLuzio, Willow R and Whitesides, George M and Stone, Howard A},
  title = {Swimming in circles: motion of bacteria near solid boundaries},
  journal = {Biophysical Journal},
  shortjournal = {Biophys J},
  year = {2006},
  volume = {90},
  number = {2},
  pages = {400--412},
  doi = {10.1529/biophysj.105.069401},
  pmid = {16239332},
  issn = {0006-3495}}

@article{Asymmetric_self_propelling,
  title = {Circular Motion of Asymmetric Self-Propelling Particles},
  author = {K{\"u}mmel, Felix and ten Hagen, Borge and Wittkowski, Raphael and Buttinoni, Ivo and Eichhorn, Ralf and Volpe, Giovanni and L{\"o}wen, Hartmut and Bechinger, Clemens},
  journal = {Phys. Rev. Lett.},
  volume = {110},
  issue = {19},
  pages = {198302},
  numpages = {5},
  year = {2013},
  month = {May},
  publisher = {American Physical Society},
  doi = {10.1103/PhysRevLett.110.198302},
  url = {https://link.aps.org/doi/10.1103/PhysRevLett.110.198302}}

@article{Temp_concept_active_colloid,
author = {Ming Han  and Jing Yan  and Steve Granick  and Erik Luijten },
title = {Effective temperature concept evaluated in an active colloid mixture},
journal = {Proceedings of the National Academy of Sciences},
volume = {114},
number = {29},
pages = {7513-7518},
year = {2017},
doi = {10.1073/pnas.1706702114}}

@article{Brownian_circle_swimmer,
  author = {van Teeffelen, Sven and Löwen, Hartmut},
  title = {Dynamics of a Brownian circle swimmer},
  journal = {Physical Review. E, Statistical, Nonlinear, and Soft Matter Physics},
  shortjournal = {Phys Rev E Stat Nonlin Soft Matter Phys},
  year = {2008},
  volume = {78},
  number = {2 Pt 1},
  pages = {020101},
  doi = {10.1103/PhysRevE.78.020101},
  pmid = {18850771},
  issn = {1539-3755}}

@article{Active_rotors_2011,
doi = {10.1209/0295-5075/92/64004},
url = {https://doi.org/10.1209/0295-5075/92/64004},
year = {2011},
month = {jan},
publisher = {},
volume = {92},
number = {6},
pages = {64004},
author = {Leoni, M. and Liverpool, T. B.},
title = {Dynamics and interactions of active rotors},
journal = {Europhysics Letters}}

@article{Aggregation_chiral_spinners,
  author = {Grzybowski, Bartosz A and Whitesides, George M},
  title = {Dynamic aggregation of chiral spinners},
  journal = {Science (New York, N.Y.)},
  shortjournal = {Science},
  year = {2002},
  volume = {296},
  number = {5568},
  pages = {718--721},
  doi = {10.1126/science.1068130},
  pmid = {11976449},
  issn = {1095-9203}}

@article{Micro_flock_micro_clusters,
  author = {Levis, Demian and Liebchen, Benno},
  title = {Micro-flock patterns and macro-clusters in chiral active Brownian disks},
  journal = {Journal of Physics. Condensed Matter : An Institute of Physics Journal},
  shortjournal = {J Phys Condens Matter},
  year = {2018},
  volume = {30},
  number = {8},
  pages = {084001},
  doi = {10.1088/1361-648X/aaa5ec},
  pmid = {29309273},
  issn = {1361-648X}}

@article{odd_viscosity_elasticity,
   author = "Fruchart, Michel and Scheibner, Colin and Vitelli, Vincenzo",
   title = "Odd Viscosity and Odd Elasticity", 
   journal= "Annual Review of Condensed Matter Physics",
   year = "2023",
   volume = "14",
   number = "Volume 14, 2023",
   pages = "471-510",
   doi = "https://doi.org/10.1146/annurev-conmatphys-040821-125506",
   url = "https://www.annualreviews.org/content/journals/10.1146/annurev-conmatphys-040821-125506",
   publisher = "Annual Reviews",
   issn = "1947-5462",
   type = "Journal Article"}

@Article{rotating_disks_finiteRe,
author={Goto, Yusuke
and Tanaka, Hajime},
title={Purely hydrodynamic ordering of rotating disks at a finite Reynolds number},
journal={Nature Communications},
year={2015},
month={Jan},
day={28},
volume={6},
number={1},
pages={5994},
issn={2041-1723},
doi={10.1038/ncomms6994},
url={https://doi.org/10.1038/ncomms6994}}

@article{hyperuniform_2019,
author = {Qun-Li Lei  and Massimo Pica Ciamarra  and Ran Ni },
title = {Nonequilibrium strongly hyperuniform fluids of circle active particles with large local density fluctuations},
journal = {Science Advances},
volume = {5},
number = {1},
pages = {eaau7423},
year = {2019},
doi = {10.1126/sciadv.aau7423}}

@article{Active_turbulence_spinners,
author = {Gašper Kokot  and Shibananda Das  and Roland G. Winkler  and Gerhard Gompper  and Igor S. Aranson  and Alexey Snezhko },
title = {Active turbulence in a gas of self-assembled spinners},
journal = {Proceedings of the National Academy of Sciences},
volume = {114},
number = {49},
pages = {12870-12875},
year = {2017},
doi = {10.1073/pnas.1710188114}}

@article{Rotating_crystals_janus,
    author = {Yan, J. and Bae, S. C. and Granick, S.},
    title = {Rotating crystals of magnetic Janus colloids},
    journal = {Soft Matter},
    volume = {11},
    number = {1},
    pages = {147-153},
    year = {2015},
    month = {01},
    issn = {1744-683X},
    doi = {10.1039/c4sm01962h}}

@article{torque_driven_colloids_interfaces,
title = {Complex collective dynamics of active torque-driven colloids at interfaces},
journal = {Current Opinion in Colloid \& Interface Science},
volume = {21},
pages = {65-75},
year = {2016},
issn = {1359-0294},
doi = {https://doi.org/10.1016/j.cocis.2015.11.010},
url = {https://www.sciencedirect.com/science/article/pii/S1359029415000990},
author = {Alexey Snezhko}}

@article{Hall_like_active_chiral,
author = {Xin Lou  and Qing Yang  and Yu Ding  and Peng Liu  and Ke Chen  and Xin Zhou  and Fangfu Ye  and Rudolf Podgornik  and Mingcheng Yang },
title = {Odd viscosity-induced Hall-like transport of an active chiral fluid},
journal = {Proceedings of the National Academy of Sciences},
volume = {119},
number = {42},
pages = {e2201279119},
year = {2022},
doi = {10.1073/pnas.2201279119}}

@article{low_Re_oddhall_viscosity,
  title = {Swimming at low Reynolds number in fluids with odd, or Hall, viscosity},
  author = {Lapa, Matthew F. and Hughes, Taylor L.},
  journal = {Phys. Rev. E},
  volume = {89},
  issue = {4},
  pages = {043019},
  numpages = {13},
  year = {2014},
  month = {Apr},
  publisher = {American Physical Society},
  doi = {10.1103/PhysRevE.89.043019},
  url = {https://link.aps.org/doi/10.1103/PhysRevE.89.043019}}

@article{self_motile,
  title = {Self-Motile Colloidal Particles: From Directed Propulsion to Random Walk},
  author = {Howse, Jonathan R. and Jones, Richard A. L. and Ryan, Anthony J. and Gough, Tim and Vafabakhsh, Reza and Golestanian, Ramin},
  journal = {Phys. Rev. Lett.},
  volume = {99},
  issue = {4},
  pages = {048102},
  numpages = {4},
  year = {2007},
  month = {Jul},
  publisher = {American Physical Society},
  doi = {10.1103/PhysRevLett.99.048102},
  url = {https://link.aps.org/doi/10.1103/PhysRevLett.99.048102}
}

@article{Squirmer_rods,
    author = {Zantop, Arne W. and Stark, Holger},
    title = {Emergent collective dynamics of pusher and puller squirmer rods: swarming, clustering, and turbulence},
    journal = {Soft Matter},
    volume = {18},
    number = {33},
    pages = {6179-6191},
    year = {2022},
    month = {09},
    issn = {1744-683X},
    doi = {10.1039/d2sm00449f}
}

@article{Memb_rot_motors,
  title = {Membranes with Rotating Motors},
  author = {Lenz, Peter and Joanny, Jean-Fran{\ifmmode \mbox{\c{c}}\else \c{c}\fi{}}ois and J{\"u}licher, Frank and Prost, Jacques},
  journal = {Phys. Rev. Lett.},
  volume = {91},
  issue = {10},
  pages = {108104},
  numpages = {4},
  year = {2003},
  month = {Sep},
  publisher = {American Physical Society},
  doi = {10.1103/PhysRevLett.91.108104},
  url = {https://link.aps.org/doi/10.1103/PhysRevLett.91.108104}
}

@article{Bubble_review,
doi = {10.1088/1742-5468/ae3d28},
url = {https://doi.org/10.1088/1742-5468/ae3d28},
year = {2026},
month = {feb},
publisher = {IOP Publishing},
volume = {2026},
number = {2},
pages = {024001},
author = {Caprini, Lorenzo and Petrini, Alessandro and Marini Bettolo Marconi, Umberto},
title = {Modeling chiral active particles: from circular motion to odd interactions},
journal = {Journal of Statistical Mechanics: Theory and Experiment}
}

@article{acetate_chlamy,
  author = {Zhang, Ningning and Venn, Benedikt and Bailey, Catherine E and Xia, Ming and Mattoon, Erin M and Mühlhaus, Timo and Zhang, Ru},
  title = {Moderate high temperature is beneficial or detrimental depending on carbon availability in the green alga Chlamydomonas reinhardtii},
  journal = {Journal of Experimental Botany},
  shortjournal = {J Exp Bot},
  year = {2024},
  volume = {75},
  number = {3},
  pages = {979--1003},
  doi = {10.1093/jxb/erad405},
  pmid = {37877811},
  issn = {1460-2431},
}

@Article{Adhesion_flagella,
author={Kreis, Christian Titus
and Le Blay, Marine
and Linne, Christine
and Makowski, Marcin Michal
and B{\"a}umchen, Oliver},
title={Adhesion of Chlamydomonas microalgae to surfaces is switchable by light},
journal={Nature Physics},
year={2018},
month={Jan},
day={01},
volume={14},
number={1},
pages={45-49},
issn={1745-2481},
doi={10.1038/nphys4258},
url={https://doi.org/10.1038/nphys4258}
}

@article{sineshchekov2002two,
  author = {Sineshchekov, Oleg A and Jung, Kwang-Hwan and Spudich, John L},
  title = {Two rhodopsins mediate phototaxis to low- and high-intensity light in Chlamydomonas reinhardtii},
  journal = {Proceedings of the National Academy of Sciences of the United States of America},
  shortjournal = {Proc Natl Acad Sci U S A},
  year = {2002},
  volume = {99},
  number = {13},
  pages = {8689--8694},
  doi = {10.1073/pnas.122243399},
  pmid = {12060707},
  issn = {0027-8424},
}

@article{acrylamidecoating,
  author  = {Lau, A. W. C. and Prasad, A. and Dogic, Z.},
  title   = {Condensation of isolated semi-flexible filaments driven by depletion interactions},
  journal = {EPL (Europhysics Letters)},
  volume  = {87},
  number  = {4},
  pages   = {48006},
  year    = {2009},
  doi     = {10.1209/0295-5075/87/48006}
}

@article{Trackmate,
title = {TrackMate: An open and extensible platform for single-particle tracking},
journal = {Methods},
volume = {115},
pages = {80-90},
year = {2017},
note = {Image Processing for Biologists},
issn = {1046-2023},
doi = {https://doi.org/10.1016/j.ymeth.2016.09.016},
author = {Jean-Yves Tinevez and Nick Perry and Johannes Schindelin and Genevieve M. Hoopes and Gregory D. Reynolds and Emmanuel Laplantine and Sebastian Y. Bednarek and Spencer L. Shorte and Kevin W. Eliceiri}
}

@article{Micro_manager,
author = {Edelstein, Arthur and Amodaj, Nenad and Hoover, Karl and Vale, Ron and Stuurman, Nico},
title = {Computer Control of Microscopes Using µManager},
journal = {Current Protocols in Molecular Biology},
volume = {92},
number = {1},
pages = {14.20.1-14.20.17},
doi = {https://doi.org/10.1002/0471142727.mb1420s92},
year = {2010}
}

@Article{Fiji,
author={Schindelin, Johannes
and Arganda-Carreras, Ignacio
and Frise, Erwin
and Kaynig, Verena
and Longair, Mark
and Pietzsch, Tobias
and Preibisch, Stephan
and Rueden, Curtis
and Saalfeld, Stephan
and Schmid, Benjamin
and Tinevez, Jean-Yves
and White, Daniel James
and Hartenstein, Volker
and Eliceiri, Kevin
and Tomancak, Pavel
and Cardona, Albert},
title={Fiji: an open-source platform for biological-image analysis},
journal={Nature Methods},
year={2012},
month={Jul},
day={01},
volume={9},
number={7},
pages={676-682},
}

@misc{MATLAB,
  title        = {{MATLAB} version 23.2.0 (R2023b)},
  author       = {{The MathWorks Inc.}},
  organization = {The MathWorks Inc.},
  address      = {Natick, Massachusetts, United States},
  year         = {2023},
  url          = {https://www.mathworks.com}
}

@misc{tracking_dufresne,
  title={The matlab particle tracking code repository},
  author={Blair, Daniel and Dufresne, Eric},
  year={2008}
}

@article{Search_Strategies,
  author  = {O'Brien, W. John and Browman, Howard I. and Evans, Barbara I.},
  title   = {Search Strategies of Foraging Animals},
  journal = {American Scientist},
  volume  = {78},
  number  = {2},
  pages   = {152--160},
  year    = {1990}
}

@article{Levy_strategies,
  author  = {Lomholt, Michael A. and Koren, Tal and Metzler, Ralf and Klafter, Joseph},
  title   = {L{\'e}vy strategies in intermittent search processes are advantageous},
  journal = {Proceedings of the National Academy of Sciences of the United States of America},
  volume  = {105},
  number  = {32},
  pages   = {11055--11059},
  year    = {2008},
  doi     = {10.1073/pnas.0803117105}
}

@article{Intermitten_ABP,
  author  = {Caraglio, Michele and Kaur, Harpreet and Fiderer, Lukas J. and L{\'o}pez-Incera, Andrea and Briegel, Hans J. and Franosch, Thomas and Mu{\~n}oz-Gil, Gorka},
  title   = {Learning how to find targets in the micro-world: the case of intermittent active {Brownian} particles},
  journal = {Soft Matter},
  volume  = {20},
  pages   = {2008--2016},
  year    = {2024},
  doi     = {10.1039/d3sm01680c}
}

@article{Bacteria_motility_confined,
  author  = {Zhang, Haibei and Wetherington, Miles T. and Ko, Hungtang and FitzGerald, Cody E. and Luzzatto, Leone V. and Kov{\'a}cs, Istv{\'a}n A. and Munro, Edwin M. and Nirody, Jasmine A.},
  title   = {Bacterial Motility Patterns Vary Smoothly with Spatial Confinement and Disorder},
  journal = {PRX Life},
  volume  = {4},
  pages   = {013002},
  year    = {2026},
  doi     = {10.1103/7hgr-pssv}
}

@article {Debs,
article_type = {journal},
title = {Strong confinement of active microalgae leads to inversion of vortex flow and enhanced mixing},
author = {Mondal, Debasmita and Prabhune, Ameya G and Ramaswamy, Sriram and Sharma, Prerna},
editor = {Goldstein, Raymond E and Akhmanova, Anna},
volume = 10,
year = 2021,
month = {nov},
pub_date = {2021-11-22},
pages = {e67663},
citation = {eLife 2021;10:e67663},
doi = {10.7554/eLife.67663},
journal = {eLife},
issn = {2050-084X},
publisher = {eLife Sciences Publications, Ltd},
}

\end{document}